\documentclass[aps,prb,reprint,amsmath,amssymb,nofootinbib,longbibliography,floatfix]{revtex4-2}
\usepackage[T1]{fontenc}
\usepackage[utf8]{inputenc}
\usepackage{lmodern}
\usepackage{bm,graphicx,booktabs}
\usepackage{microtype}
\usepackage{xcolor}
\usepackage[colorlinks=true,linkcolor=blue!45!black,citecolor=blue!45!black,urlcolor=blue!45!black]{hyperref}
\hypersetup{pdftitle={Directional spectroscopy of quantum Hall edge correlations},pdfauthor={Eugene V. Sukhorukov},pdfsubject={Directional spectroscopy of quantum Hall edge correlations}}
\newcommand{\ii}{\mathrm{i}}
\newcommand{\dd}{\mathrm{d}}
\newcommand{\uu}{\mathrm{u}}
\newcommand{\cV}{\mathcal V}
\newcommand{\cA}{\mathcal A}
\newcommand{\cT}{\mathcal T}
\newcommand{\cR}{R}
\newcommand{\ellv}{\boldsymbol\ell}
\begin{document}
\title{Directional spectroscopy of quantum Hall edge correlations}
\author{Eugene V. Sukhorukov}
\affiliation{Department of Physics, University of Geneva, CH-1211 Geneva, Switzerland}
\date{17 December 2026}
% RI-006, Abstract, editorial revision, 16 December 2026.
\begin{abstract}
We propose a spectrometer of quantum Hall edge correlations based on
mean electrical currents through two spatially separated weak tunneling
contacts. Interchanging a biased injector and an unbiased detector probes
downstream and upstream propagation at fixed magnetic field.
For a local Abelian edge model, we calculate the remote currents at
fourth order in the tunneling amplitudes. With known charge and
temperature, local and directional currents determine the tunneling
scaling dimension and exchange angle of a dominant quasiparticle.
When propagation delays are unresolved, the difference and sum of the
directional responses separate the sine and cosine dependence on the
angle. For the charge-$e/3$ doublet of the disorder-dominated $\nu=2/3$
edge, the directional currents determine a single mixture parameter for
the two contacts, even when the mixing is coherent.
We retain the relative charge--neutral delay in the full response,
allowing it to be fitted together with the angle or the mixture parameter.
For one nonchiral excitation, the leading flight-time correction scales
as a fractional power of the dimensionless delay; the ratio of its
directional coefficients carries statistical information.
The leading large-bias coefficients are independent of flight time in
the ballistic model. In the thermally resolved limit at fixed
bias-to-temperature ratio, the downstream response of the doublet is
independent of the mixture parameter, while the upstream response is
proportional to it. Their signed ratio then gives a direct measure of
this parameter.
Pair measurements can also supply the parameters for correcting
three-path interference amplitudes for leading propagation effects.
\end{abstract}

\maketitle
% RI-006, Introduction, revised reading draft, 16 December 2026.
\section{Introduction}
\label{sec:introduction}

Fractional quantum Hall edges provide access to the properties of an
interacting quantum fluid through electrical transport~\cite{Wen1990,Wen1995}.
The excitation
transferred by a point contact is characterized by its charge, its
scaling dimension, and its exchange statistics.
In an Abelian edge with counterpropagating modes, the local tunneling
exponent is determined by the sum of the correlation weights of both propagation directions,
whereas the exchange angle depends on their
difference~\cite{Haldane1995,Levkivskyi2009}.
Identifying the excitation selected by a tunneling contact therefore
requires information about its directional correlations as well as
its local scaling.

Several experimental methods now provide access to these properties.
Shot noise established fractional charge~\cite{Saminadayar1997,dePicciotto1997},
and noise generated at a constriction revealed upstream neutral
propagation~\cite{Bid2010}. Upstream neutral modes have also been
detected through a thermoelectric current generated by heating a
quantum dot~\cite{Gurman2012}.
Measurements of a tunable junction between filling factors $1/3$ and
$1$ have also resolved the crossover between coherent and incoherent
charge and neutral transport expected for a disorder-dominated edge
phase~\cite{Hashisaka2023}.
The thermal-to-shot-noise crossover and local tunneling curves have
also enabled quantitative measurements of scaling
dimensions~\cite{Schiller2022,Veillon2024,GuerreroSuarez2025}.
Interferometry, anyon collisions, and time-domain braiding supply
complementary probes of exchange
statistics~\cite{Nakamura2020,Rosenow2016,Bartolomei2020,Ruelle2025}.

These probes face different dynamical constraints. Theory predicts
that upstream neutral modes can suppress Mach--Zehnder interference
visibility~\cite{Goldstein2016}. Experimentally, their presence has
been correlated with the loss of fringes~\cite{Bhattacharyya2019}.
Even after the charge and local exponent have been measured, the
distribution of correlations between downstream and upstream modes
can remain undetermined. This motivates measuring how the disturbance
produced at one contact changes tunneling at another.

Spatially separated tunneling contacts provide a natural setting for
such a measurement. Earlier theories showed how quasiparticle
statistics enters cross correlations of the currents at two
tunneling contacts~\cite{Safi2001,Kim2005}. Studies of dilute Laughlin quasiparticles
and anyon braiding evaluated currents and noise generated jointly by
an injector and a detector, including terms of fourth order in the
tunneling amplitudes~\cite{KaneFisher2003,LeeHanSim2019}.
Partitioning diluted anyons has enabled experimental extraction of
a braiding phase from current noise in a two-contact
geometry~\cite{Lee2023}.
Comparing dilute and full incident beams has also been proposed as a
way to extract statistical phases from mean-current
measurements~\cite{Schiller2023}.
Related higher-order electrical probes have been studied for pair
injection and spin entanglement in Luttinger
liquids~\cite{RecherLoss2002,Schroer2014}.
Here we use the two propagation directions as complementary probes
of the same tunneling excitation.

\begin{figure}[tbp]
 \centering
 \includegraphics[width=\columnwidth]{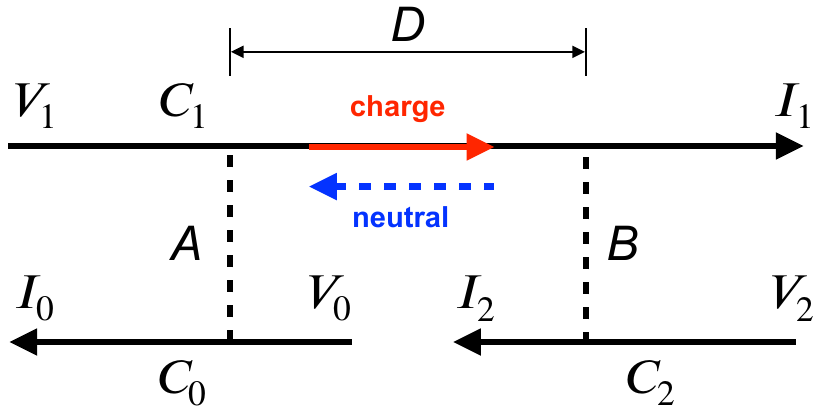}
 \caption{Two-QPC spectrometer. Solid lines denote continuous edge
 sectors $C_a$, with incoming voltages $V_a$ and collected excess
 currents $I_a$. Contacts $A$ and $B$, with amplitudes
 $\Gamma_A\equiv\Gamma_{10}$ and $\Gamma_B\equiv\Gamma_{21}$,
 couple the outer sectors to the shared edge $C_1$.
 Their separation is $D>0$. Black and red arrows indicate
 downstream electrical propagation; the dashed blue arrow indicates
 upstream neutral propagation when present. The source preparations
 are specified in Table~\ref{tab:bias_preparations}.}
 \label{fig:setup}
\end{figure}

Figure~\ref{fig:setup} shows the two-contact spectrometer.
Two weak quantum point contacts $A$ and $B$, with tunneling amplitudes
$\Gamma_A$ and $\Gamma_B$, couple a common continuous edge to two
outer edge sectors. One contact
injects quasiparticles, while the other
is unbiased and detects the resulting change of edge correlations
through a mean electrical current. Switching the source voltage between
the two outer sectors interchanges injection and detection at fixed
magnetic field and contact settings. The two measurements then
probe downstream and upstream propagation along the common edge.
An upstream neutral mode can affect the detector current even though
it transports no electrical charge between the contacts: charge is
exchanged locally across the detector. Since an isolated unbiased
contact has zero mean tunneling current, the remote signal starts at
order $|\Gamma_A|^2|\Gamma_B|^2$. We evaluate this leading mixed
current in the regime where both contacts and the injection-induced
disturbance remain perturbative.

Our quantitative treatment uses a local Abelian edge model with one
downstream charged mode and, when present, one upstream neutral mode.
We first determine the information in the two directional currents
when the relative propagation delays are unresolved on the thermal
and voltage time scales. For one dominant quasiparticle species, the
two directional response functions can be expressed through known
voltage functions fixed by the local scaling dimension. The difference
of the directional responses is proportional to the sine of the
exchange angle, whereas their sum depends linearly on its cosine.
Local tunneling measurements
and the two signed remote currents can thus determine the directional
correlation weights of the selected excitation. The large-bias power laws can be approached slowly; the full
voltage curves are therefore preferable for determining the angle.

The same measurement also resolves information about mixtures that
local currents cannot separate. We consider the two charge-$e/3$
components of the disorder-dominated Kane--Fisher--Polchinski (KFP)
edge at filling $\nu=2/3$~\cite{Kane1994}.
Their local scaling dimensions coincide, but the neutral correlations
between the contacts depend on whether the same or different components
tunnel there. The same two response functions also describe coherent
mixing of the doublet at the contacts at the $SU(2)$-symmetric fixed point.
Fitting the two remote-current curves determines one parameter, the
overlap of the contact polarizations on the shared edge. For
component-preserving tunneling in a common basis, this overlap is the
product of the normalized component imbalances. A single contact pair
cannot determine the two polarizations separately.

Finite propagation times are part of this inference problem. Propagation
of the charged and neutral modes between the contacts changes the directional voltage curves
and can imitate a change of statistical angle or mixture parameter
if their effect is omitted. We retain the relative propagation delay
in the full fourth-order currents and fit it together with the
parameter of interest. The approach to the unresolved limit also has
a useful analytic structure: for a selected nonchiral excitation, the leading
correction is a fractional power of the dimensionless delay. It can
therefore be appreciable even when that delay is small. When the
leading term accurately describes the correction, the ratio of its two directional coefficients
provides another simple measure of the exchange angle. Otherwise,
the complete current functions provide the appropriate fit without
first subtracting an assumed unresolved response. We also find that
the coefficients of the leading large-bias power law in both directions
are unchanged at fixed finite flight time in the ideal ballistic model.
This does not imply that the full currents are delay independent.

A particularly simple result for the KFP doublet emerges when the
relative charge--neutral delay is much longer than the thermal correlation time
at fixed bias-to-temperature ratio. The downstream response then
becomes independent of the polarization overlap, while the upstream
response is proportional to it. The signed ratio of the two currents
can determine the overlap without absolute contact calibration,
provided the reference responses are nonzero and the readouts are
relatively calibrated.

These measurements complement the three-path interferometric proposal
of Ref.~\cite{Sukhorukov2026}. There, direct tunneling through one
contact interferes with a two-step transfer through the other two,
producing a flux-dependent current at cubic order in the tunneling
amplitudes. The two drain oscillation
amplitudes separate directional information. Once the scaling dimension
is known, their ratio determines the exchange angle in the
unresolved-flight limit. The open device requires only two contacts
and no flux sweep; its useful remote signal is fourth order, compared
with the cubic harmonic of the three-contact interferometer.
Pairwise mean-current
measurements on the same sample can determine the parameters and
relative delays needed to calculate the leading propagation corrections
to the amplitudes and phases of the interference oscillations, for
a selected species or component-preserving tunneling of the doublet
in a common basis. The corrected amplitudes can then be compared with the earlier
unresolved-flight ratio when the leading correction is sufficient.
The open two-contact device thus
provides an independent spectroscopic measurement and a way to support
the interpretation of an interference experiment.

The paper is organized as follows.
Section~\ref{sec:device} defines the device, edge model, and measured
currents. Sections~\ref{sec:directional_response} and
\ref{sec:finite_flight} develop spectroscopy in the unresolved limit
and at finite flight time, respectively.
Section~\ref{sec:interferometer_application} describes the application
to three-path interferometry. The appendices give the current
integrals and their limiting forms.

% RI-006, Section II, integrated reading draft v4, 14 December 2026.
% This is a new manuscript; no previous PAPER source is replaced.
\section{Device, preparation, and measured currents}
\label{sec:device}

The primary measurement uses a voltage-biased injector quantum point
contact (QPC) and a spatially separated detector QPC whose reservoir
voltage difference is zero. The two contacts are coupled by a continuous
quantum Hall edge segment. We measure the mean current generated at the
detector by the disturbance from the injector and refer to it as the
\emph{remote current}. Exchanging the biased outer terminal interchanges
injection and detection and probes propagation in the opposite direction
at the same magnetic field. No closed loop or magnetic-flux sweep is
required.

\subsection{Device and bias configurations}
\label{sec:device_geometry}

Figure~\ref{fig:setup} shows three reservoir-fed edge sectors $C_a$, with
$a=0,1,2$. The coordinate on each sector increases in the downstream
electrical direction. On the common sector $C_1$, contact $A$ is upstream
of contact $B$, and their separation is
$D=x_{1,d}-x_{1,u}>0$. The contact amplitudes are labeled by their
destination and source:
\begin{equation}
 \begin{aligned}
 \Gamma_A&\equiv\Gamma_{10}:C_0\longrightarrow C_1,
 \\
 \Gamma_B&\equiv\Gamma_{21}:C_1\longrightarrow C_2.
 \end{aligned}
 \label{eq:II_links}
\end{equation}
Each QPC also permits the Hermitian-conjugate transfer. These transfer
orientations fix notation; the propagation direction of an edge mode is
specified separately.

The incoming states in each sector are prepared at voltage $V_a$ and a
common temperature $T$, including any incoming neutral modes. Throughout,
$T$ is in energy units; a temperature in kelvin is replaced by
$k_{\mathrm B}T_e$. For each voltage setting, external sources maintain the reservoir
potentials at their prescribed values. In the uncoupled reference, each
sector is in equilibrium with its reservoir. Tunneling at the biased
contact changes the correlations on the shared edge at second order in
the injector amplitude. This perturbation can propagate to the detector
along the continuous segment between $A$ and $B$, which contains no
equilibrating reservoir.

We work in the regime where electrical charge propagates downstream and
upstream modes, when present, are neutral. The measured $I_b$ is the
stationary excess downstream current collected in terminal $b$, relative
to the QPC-off device at the same voltages and temperature. Positive $I_b$
means additional positive charge entering that terminal. Since the
incident electrical current is fixed, this excess equals the net charge
injected into sector $b$ by tunneling.

With sector $0$ biased, $A$ injects and $B$ detects; with sector $2$
biased, these roles are reversed. The measured remote currents are
\begin{align}
 I_{2\leftarrow0}(V,T)&=I_2\big|_{(V_0,V_1,V_2)=(V,0,0)},
 \label{eq:II_forward}\\
 I_{0\leftarrow2}(V,T)&=I_0\big|_{(V_0,V_1,V_2)=(0,0,V)}.
 \label{eq:II_reverse}
\end{align}
The comparison is made at fixed magnetic field and fixed contact
settings. An isolated unbiased detector
has zero mean tunneling current, and an isolated injector cannot feed the
remote terminal. A nonzero remote current therefore requires both QPCs.
If the central reservoir potential is allowed to float, or a direct link
between the outer sectors is added, the readout can acquire a current
without this same two-contact mechanism.

The same open device also permits a central-source preparation,
$V_1=V$ and $V_0=V_2=0$, in which both QPCs are biased and the currents
$I_0$ and $I_2$ are measured simultaneously. These currents contain
isolated-contact contributions already at second order. Extracting the
mixed fourth-order response is therefore a separate step in this
preparation. Table~\ref{tab:bias_preparations} collects the voltage
settings without changing the geometry.

\begin{table}[t]
 \caption{Voltage preparations of the two-QPC device. The first two
 rows define the remote measurements. In the central-source setting,
 the two readouts also contain local second-order currents.}
 \label{tab:bias_preparations}
 \begin{ruledtabular}
 \begin{tabular}{lccc l}
 Preparation & $V_0$ & $V_1$ & $V_2$ & Readout \\
 \hline
 Downstream remote & $V$ & $0$ & $0$ & $I_{2\leftarrow0}$ \\
 Upstream remote & $0$ & $0$ & $V$ & $I_{0\leftarrow2}$ \\
 Central source & $0$ & $V$ & $0$ & $I_0,\ I_2$
 \end{tabular}
 \end{ruledtabular}
\end{table}

Adding a third contact, $\Gamma_{02}:C_2\to C_0$, connects this
spectrometer to the three-path interferometer of
Ref.~\cite{Sukhorukov2026}. We return to that application after developing
the spectroscopy of the open device.

\subsection{Edge model and quasiparticle tunneling}
\label{sec:device_model}

The three sectors are assumed to realize the same local Abelian edge
theory~\cite{Wen1995}. It is convenient to use its propagation eigenmodes,
with real bosonic fields $\phi_{aj}$, positive speeds $u_j$, and
$v_j=\sigma_j u_j$, where $\sigma_j=\pm1$. The uncoupled Hamiltonian and
equal-time algebra are
\begin{align}
 H_0&=\frac{\hbar}{4\pi}\sum_{a,j}u_j
       \int\dd x\,(\partial_x\phi_{aj})^2,
 \label{eq:II_H0}\\
 [\partial_x\phi_{aj}(x),\phi_{bk}(y)]
   &=2\pi\ii\,\sigma_j\delta_{ab}\delta_{jk}\delta(x-y).
 \label{eq:II_algebra}
\end{align}
Thus a fluctuation obeys
$(\partial_t+v_j\partial_x)\phi_{aj}=0$. Local interactions enter the mode
speeds and the decomposition of a quasiparticle into these modes.
Dispersion, relaxation between the contacts, and spatially nonlocal
interactions are outside this model.

For a selected quasiparticle labeled by $\ellv$, write its annihilation
operator as
\begin{equation}
 \begin{gathered}
 \cV_{\ellv,a}(x)=:
 \exp\!\left[\ii\sum_j p_j\phi_{aj}(x)\right]:,
 \\
 [Q_a,\cV_{\ellv,b}]=-q_{\ellv}\delta_{ab}\cV_{\ellv,b},
 \end{gathered}
 \label{eq:II_vertex}
\end{equation}
where $Q_a$ is the charge of sector $a$ and $q_{\ellv}>0$ is the
transferred charge. The coefficients $p_j$ specify which modes are
excited. In the $K$-matrix basis, write
$\boldsymbol\varphi_a=M\boldsymbol\phi_a$; then
$\boldsymbol p=M^T\ellv$. This is the propagation-basis convention of
Ref.~\cite{Sukhorukov2026}. The charge is
$q_{\ellv}=e\,\boldsymbol t^TK^{-1}\ellv$, with
$\boldsymbol t$ the charge vector and $e>0$. We treat this charge as an
independently calibrated input.

The directional correlation weights and exponent are
\begin{equation}
 \begin{gathered}
 \delta_+=\sum_{v_j>0}p_j^2,
 \qquad
 \delta_-=\sum_{v_j<0}p_j^2,
 \\
 \Delta_{\ellv}=\delta_++\delta_-.
 \end{gathered}
 \label{eq:II_weights}
\end{equation}
The scaling dimension of the single-edge vertex is
$h_{\ellv}=\Delta_{\ellv}/2$, while a QPC transfer between identical edges has
dimension $\Delta_{\ellv}$. Its Abelian exchange angle satisfies
$\theta_{\ellv}=\pi(\delta_+-\delta_-)$ modulo $2\pi$. The weights
$\delta_\pm$ describe correlations, rather than fractions of electric
charge. In particular, a quasiparticle can have $\delta_->0$ even though
the upstream modes carry no net electrical charge. A selected vertex is
purely downstream when $\delta_-=0$.

The finite distance between the contacts produces mode-dependent time
shifts in the vertex correlations. We keep this spatial dependence when
calculating propagation from one QPC to the other. In the voltage-phase
representation, uncoupled operators evolve with
$K_0=H_0-\sum_a V_aQ_a$, and $\langle\cdots\rangle_0$ denotes the average
with $\rho_0=Z_0^{-1}\exp(-K_0/T)$. After static endpoint phases are
absorbed into the contact amplitudes, the equilibrium fluctuation
correlator is
\begin{align}
 G_{\ellv}^{>}(X,t)
 &\equiv\big\langle\cV_{\ellv,a}(X,t)
                   \cV_{\ellv,a}^{\dagger}(0,0)\big\rangle_0\nonumber\\
 &=\prod_j g_{p_j^2}^{>}(t-X/v_j),
 \label{eq:II_spatial_correlator}\\
 g_{\alpha}^{>}(t)
 &=\lim_{\epsilon\to0^+}
 \left[\frac{\pi T\tau_0/\hbar}
 {\sin\!\left\{\frac{\pi T}{\hbar}(\epsilon+\ii t)\right\}}
 \right]^{\alpha}.
 \label{eq:II_thermal_correlator}
\end{align}
Here $\tau_0$ fixes the vertex normalization. The positive regulator
specifies the analytic continuation of each fractional power; it is
retained until the complete current expression is formed. Static
normalizations are included consistently in the QPC amplitudes. Operators
on distinct sectors have one fixed global ordering, consistent with
commuting local tunneling operators at spatially separated, noncrossing
contacts (see Refs.~\cite{Safi2001,Guyon2002} for the role of Klein
factors in multiterminal tunneling). Their exchange phases are retained
when products of tunneling operators are evaluated.

For one downstream charged mode and one upstream neutral mode,
Eq.~\eqref{eq:II_spatial_correlator} on the common segment becomes
\begin{equation}
 \begin{gathered}
 G_{\ellv}^{>}(D,t)
 =g_{\delta_+}^{>}(t-t_c)\,
  g_{\delta_-}^{>}(t+t_n),
 \\
 t_c=\frac{D}{v_c},\qquad t_n=\frac{D}{|v_n|}.
 \end{gathered}
 \label{eq:II_two_mode_correlator}
\end{equation}
When both modes participate, the two propagation fronts occur at $t=t_c$
and $t=-t_n$. Their
separation defines the relative flight time and the corresponding
dimensionless variables,
\begin{equation}
 t_*=t_c+t_n,
 \qquad
 x=\frac{q_{\ellv}V}{T},
 \qquad
 \zeta=\frac{Tt_*}{\hbar}.
 \label{eq:II_flight_scales}
\end{equation}
This representation keeps the propagation delays explicitly. A
short-flight expansion additionally requires $\zeta\ll1$ and
$|x|\zeta\ll1$; these limits will be taken only after the current has been
assembled. Our main quantitative example is the
Kane--Fisher--Polchinski edge at $\nu=2/3$~\cite{Kane1994}. Its two
charge-$e/3$ tunneling components have
$\delta_+=1/6$, $\delta_-=1/2$, and $\Delta_{\ellv}=2/3$.
Their neutral coefficients have opposite signs. These signs drop out of
an individual two-point function but enter the response involving both
contacts. We restrict the doublet analysis to charge-$e/3$ tunneling;
the charge-$2e/3$ excitation of the same edge has the same local
scaling dimension but is not included in this sector~\cite{Ferraro2010}.
Shot-noise measurements of this state have found effective charges
$2e/3$ and $e/3$ in different temperature regimes~\cite{Bid2009}.
The dominant charge must therefore be established independently of
the local scaling law.

The contact labels $A$ and $B$ abbreviate the ordered pairs $10$ and
$21$ for both amplitudes and tunneling operators. The directed transfers
and their released electrochemical energies are
\begin{equation}
 \begin{aligned}
 \cA_A\equiv\cA_{10}
   &=\cV_{\ellv,1}^{\dagger}(x_{1,u})\cV_{\ellv,0}(x_{0,d}),\\
 \cA_B\equiv\cA_{21}
   &=\cV_{\ellv,2}^{\dagger}(x_{2,u})\cV_{\ellv,1}(x_{1,d}),\\
 \epsilon_A\equiv\epsilon_{01}&=q_{\ellv}(V_0-V_1),\\
 \epsilon_B\equiv\epsilon_{12}&=q_{\ellv}(V_1-V_2).
 \end{aligned}
 \label{eq:II_transfers}
\end{equation}
As in Ref.~\cite{Sukhorukov2026}, amplitude indices name the destination
first, whereas energy indices name the source first. In the voltage-phase
representation, the tunneling Hamiltonian is
\begin{equation}
 \begin{aligned}
 H_T(t)&=\sum_{\alpha=A,B}
       [\cT_\alpha(t)+\cT_\alpha^{\dagger}(t)],\\
 \cT_\alpha(t)&=\Gamma_\alpha
       e^{-\ii\epsilon_\alpha t/\hbar}\cA_\alpha(t),
 \end{aligned}
 \label{eq:II_HT}
\end{equation}
with $\cT_A\equiv\cT_{10}$ and $\cT_B\equiv\cT_{21}$.
The explicit phase accounts for the electrochemical energy released by
the transfer. The amplitudes $\Gamma_\alpha$ have units of energy in this
vertex normalization. The two remote preparations have
$(\epsilon_A,\epsilon_B)=(q_{\ellv}V,0)$ and
$(0,-q_{\ellv}V)$, respectively. We first write the current for one selected quasiparticle species.
For the KFP doublet, we first take separate amplitudes
$\Gamma_{\alpha,+}$ and $\Gamma_{\alpha,-}$, $\alpha=A,B$, for transfers
that preserve the component index at each QPC.
Equation~\eqref{eq:II_HT} then includes a sum over the two components.
The fourth-order current contains responses involving the same or
opposite components at the two contacts. In
Sec.~\ref{sec:KFP_components} we also allow coherent transfers between
components, described by a matrix of tunneling amplitudes at each
contact. The common charge fixes the voltage phase in either case.
The contact settings and the relative amplitudes are assumed fixed
during the voltage scan and source reversal.

\subsection{Mean currents and perturbative expansion}
\label{sec:device_currents}

The current operator follows from the charge transferred by
Eq.~\eqref{eq:II_HT},
\begin{equation}
 \widehat I_b(t)=\frac{\ii}{\hbar}[H_T(t),Q_b],
 \qquad I_b=\langle\widehat I_b\rangle.
 \label{eq:II_current_operator}
\end{equation}
Writing $j_\alpha$ for the mean transfer current in the orientation of
Eq.~\eqref{eq:II_links}, the two-contact device gives
\begin{equation}
 I_0=-j_A,\qquad I_1=j_A-j_B,\qquad I_2=j_B.
 \label{eq:II_incidence}
\end{equation}
Thus $\sum_b I_b=0$. Both contacts contribute to the current in the
shared sector; their opposite signs express charge conservation.

\begin{figure}[tbp]
 \centering
 \includegraphics[width=\columnwidth]{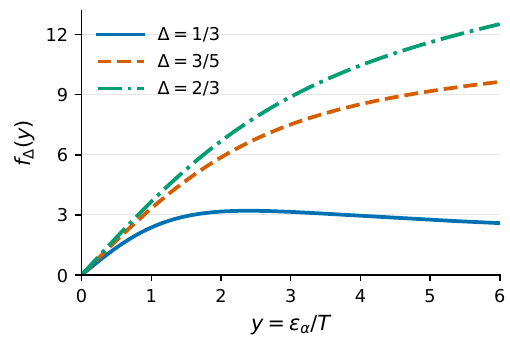}
 \caption{Dimensionless local-current function $f_\Delta(y)$ in
 Eq.~\eqref{eq:A_local_function}, for three QPC scaling dimensions
 $\Delta=\Delta_{\ellv}$.
 The horizontal variable is the released energy at the contact in
 units of temperature. Multiplication by $(q_{\ellv}T/\hbar)p_\alpha$
 gives the leading local current in Eq.~\eqref{eq:II_local_current}.
 The curves retain their absolute normalization; negative bias follows
 from oddness.}
 \label{fig:local_function}
\end{figure}

The leading mean transfer through an individual contact is second order
in its tunneling amplitude. It is the difference between forward and
reverse tunneling rates of the two equilibrium edges joined at that
contact. For one selected quasiparticle,
\begin{equation}
 j_\alpha^{(2)}=\frac{q_{\ellv}T}{\hbar}\,p_\alpha(T)
 f_{\Delta_{\ellv}}\!\left(\frac{\epsilon_\alpha}{T}\right),
 \qquad \alpha=A,B,
 \label{eq:II_local_current}
\end{equation}
where the dimensionless contact strength is
\begin{equation}
 p_\alpha(T)=\frac{|\Gamma_\alpha|^2\tau_0^{2\Delta_{\ellv}}}{\hbar^2}
       \left(\frac{T}{\hbar}\right)^{2\Delta_{\ellv}-2},
 \qquad \alpha=A,B.
 \label{eq:II_contact_strengths}
\end{equation}
The strength $p_\alpha$ contains the contact amplitude and its thermal
scaling. The local current--voltage function $f_{\Delta_{\ellv}}$ is given
explicitly in Eq.~\eqref{eq:A_local_function}; it is odd and vanishes at
zero bias. Figure~\ref{fig:local_function} illustrates its dependence
on the scaling dimension. Its shape beyond linear response helps
distinguish the exponent from the contact amplitude.
An isolated-QPC voltage scan therefore fixes $p_\alpha$ once the
charge, temperature and exponent are specified. For the two KFP
components, the local contributions have the same voltage dependence and
add with strength $p_{\alpha,+}+p_{\alpha,-}$ for the component-preserving
transfers. More generally the strength is proportional to the sum of
squared moduli of the matrix elements, since the local equilibrium
two-point functions are diagonal and equal in the doublet.

In the first remote preparation $\epsilon_B=0$, so
$I_2^{(2)}=j_B^{(2)}=0$. In the reversed preparation $\epsilon_A=0$ and
$I_0^{(2)}=-j_A^{(2)}=0$. In contrast, central injection has
$(\epsilon_A,\epsilon_B)=(-q_{\ellv}V,q_{\ellv}V)$ and gives a nonzero
local second-order current in each outer readout. This is the direct
background described in Table~\ref{tab:bias_preparations}.

The first mixed contribution in the minimal device is fourth order in
the QPC amplitudes. The current operator already contains one tunneling
event, so three further events occur in the real-time expansion:
\begin{equation}
 \begin{split}
 I_b^{(4)}={}&\frac{\ii}{\hbar^3}
   \int_{-\infty}^{0}\dd t_1
   \int_{-\infty}^{t_1}\dd t_2
   \int_{-\infty}^{t_2}\dd t_3\,\\
   &\times\Big\langle
   [[[\widehat I_b(0),H_T(t_1)],H_T(t_2)],H_T(t_3)]
   \Big\rangle_0 .
 \end{split}
 \label{eq:II_quartic_current}
\end{equation}
The tunneling is switched on adiabatically. This expression is obtained
from the normalized expectation value and includes all time orderings
and current contributions at this order. We retain the complete sum
before selecting the terms quadratic in each contact's amplitudes
($|\Gamma_A|^2|\Gamma_B|^2$ for a selected species). In particular,
virtual events and local
short-time terms cannot be discarded separately. We use this complete
expansion below to derive the response functions.

For either remote preparation, the isolated-contact contributions vanish
for the reasons explained above. In the retained equal-charge sector the
first mixed current is fourth order. For one selected species,
\begin{equation}
 \begin{gathered}
 I_{\mathrm{remote}}=I_{\mathrm{remote}}^{(4)}+O(\Gamma^6),
 \\
 I_{\mathrm{remote}}^{(4)}\propto
 |\Gamma_A|^2|\Gamma_B|^2,
 \end{gathered}
 \label{eq:II_leading_order}
\end{equation}
where the remainder denotes total degree in the tunneling amplitudes.
Physically, injection changes the edge correlations at second order in
$\Gamma_A$, and the unbiased detector converts this change into a current
at second order in $\Gamma_B$. Reversing the preparation exchanges the
two roles. A directional coefficient may still vanish by chirality or
by cancellation between tunneling components.

After factoring out the two contact strengths, the stationary remote
response for one selected vertex can be written as
\begin{align}
 I_{2\leftarrow0}^{(4)}&=\frac{q_{\ellv}T}{\hbar}
                         p_Ap_B\,\cR_{\dd}(x,\zeta),\nonumber\\
 I_{0\leftarrow2}^{(4)}&=\frac{q_{\ellv}T}{\hbar}
                         p_Ap_B\,\cR_{\uu}(x,\zeta).
 \label{eq:II_remote_functions}
\end{align}
The real, dimensionless functions $R_{\dd}$ and $R_{\uu}$ describe how the
injector-induced change of edge correlations generates current at the
unbiased detector. They contain the complete mixed fourth-order response,
with voltage and flight-time dependence expressed through $x$ and
$\zeta$. The selected vertex and edge parameters are held fixed.
$R_{\dd}$ describes injection at $A$ and detection at the downstream
contact $B$; $R_{\uu}$ describes injection at $B$ and detection at the
upstream contact $A$. Their defining integrals and normalization are
given in Appendix~\ref{app:response_definition}; the next section
evaluates the responses and extends them to the two-component mixture.
At fixed temperature and contact settings, the corresponding remote
differential conductances are
\begin{equation}
 \begin{aligned}
 G_{20}^{(4)}&=\frac{q_{\ellv}^2}{\hbar}p_Ap_B\,
                \partial_x\cR_{\dd},
 \\
 G_{02}^{(4)}&=\frac{q_{\ellv}^2}{\hbar}p_Ap_B\,
                \partial_x\cR_{\uu}.
 \end{aligned}
 \label{eq:II_remote_conductances}
\end{equation}
Here $G_{20}=\partial I_2/\partial V_0$ on the first preparation, and
$G_{02}=\partial I_0/\partial V_2$ on the second. The same functions
therefore describe mean-current and source-voltage-derivative readouts.

\subsection{Regime of validity}
\label{sec:validity}

The results assume weak tunneling at the relevant thermal and bias
scales. Both QPCs must remain weak at $T$, since injection and detection
are interchanged. Temperature and bias energies must also lie below the
validity scale of the edge theory; this physical ultraviolet scale is
distinct from the analytic regulator in
Eq.~\eqref{eq:II_thermal_correlator}. The separation $D$ must exceed
microscopic edge and QPC dimensions. We consider
$0<\Delta_{\ellv}<1$ and treat the free-electron reference separately.

At $q_{\ellv}|V|\gg T$, a sufficient parametric condition for the
fourth-order treatment of the remote current is
$\hbar|I_{\mathrm{inj}}|/q_{\ellv}\ll T$, where
$I_{\mathrm{inj}}$ is the leading local injection current.
The unbiased detector has a correlation time of order $\hbar/T$;
injection remains a small perturbation when the mean number of
injected particles within this interval is small~\cite{Schiller2023}.
For $q_{\ellv}|V|\lesssim T$, the corresponding restriction is weak
local tunneling at the thermal scale.

Resolving a flight-time correction requires omitted tunneling orders
to be smaller than that correction; this additional restriction is
discussed in Sec.~\ref{sec:flight_window}.

% RI-006, Section III, integrated reading draft v4, 15 December 2026.
% Local high-bias presentation and signed-current ratio revision.
\section{Spectroscopy in the unresolved-flight limit}
\label{sec:directional_response}

A local tunneling current probes correlations at one contact. The
remote current also probes the common edge between two contacts and
therefore retains information about the propagation directions and
components of a tunneling excitation. We first explain how this
information can determine the statistical angle of a selected
quasiparticle, then give an explicit procedure for determining the
mixture parameter of the two KFP components.

\subsection{Directional response of a selected quasiparticle}
\label{sec:selected_response}

Suppose that the same quasiparticle species dominates tunneling at
both contacts over the measured voltage and temperature range. For
this species we abbreviate $q=q_{\ellv}$, $\Delta=\Delta_{\ellv}$,
and $\theta=\theta_{\ellv}$. The local exponent
$\Delta=\delta_++\delta_-$ fixes the isolated-contact voltage dependence
in Eq.~\eqref{eq:II_local_current}, but does not specify the separate
directional weights. The remote response retains this information.
With $A$ biased, the injector changes correlations that reach $B$;
after source reversal, the detector at $A$ probes the upstream response
to injection at $B$. Neutral propagation can change the charge-transfer
rates at this detector even though it carries no electrical charge
from $B$ to $A$. The measured charge is exchanged locally across the
detector QPC.

Consider first $R_{\dd}(x,0)$ and $R_{\uu}(x,0)$, the limits of the
complete responses as the relative propagation times become
unresolved on the thermal and voltage scales. The contacts retain
their spatial ordering; this limit does not merge them into one
contact. In the two-mode setting of
Eq.~\eqref{eq:II_two_mode_correlator}, the required conditions are
$\zeta\ll1$ and $|x|\zeta\ll1$. For several participating modes,
every relative delay must be unresolved. The accuracy of this
approximation will be examined in the next section.

Let $R_\Delta^{\mathrm{ch}}(x)$ denote the downstream response obtained
by assigning the full correlation weight $\Delta$ to downstream
propagation. Its explicit integral representation is
Eq.~\eqref{eq:B_chiral_reference}; its upstream response is zero.
For one selected vertex
with $0<\Delta<1$, the complete currents satisfy
\begin{equation}
 R_{\dd}(x,0)-R_{\uu}(x,0)
 =\frac{\sin\theta}{\sin(\pi\Delta)}
 R_\Delta^{\mathrm{ch}}(x).
 \label{eq:III_selected_difference}
\end{equation}
Subtracting the individual responses in
Eqs.~\eqref{eq:B_selected_down} and \eqref{eq:B_selected_up} gives
this identity. The terms common to the two directions
cancel, leaving the exchange factor $\sin\theta$, with
$\theta=\pi(\delta_+-\delta_-)$ as defined in
Sec.~\ref{sec:device_model}.

Equation~\eqref{eq:III_selected_difference} gives a measurement of this
factor once the local parameters have been determined. For a known
charge and temperature, the isolated-QPC voltage curves in
Eq.~\eqref{eq:II_local_current} constrain $\Delta$ and the contact
strengths $p_A,p_B$. The zero-bias local conductance supplies the
additional scaling $T^{2\Delta-2}$ when the bare amplitudes are fixed.
The measured remote difference then gives
\begin{equation}
 \sin\theta=
 \frac{\hbar\sin(\pi\Delta)}{qT p_Ap_B}
 \frac{I_{2\leftarrow0}^{(4)}-I_{0\leftarrow2}^{(4)}}
      {R_\Delta^{\mathrm{ch}}(x)},
 \label{eq:III_calibrated_sine}
\end{equation}
where the denominator must be nonzero. Equal contact strengths are
not required. Without this amplitude calibration, a fit of the
difference alone determines the product $p_Ap_B\sin\theta$.
Knowing the theoretical voltage dependence does not separate these
two factors.

The second independent combination of currents can resolve the
angular ambiguity of a sine measurement. Define $W_\Delta(x)$ by
Eq.~\eqref{eq:B_common_waveform}; like
$R_\Delta^{\mathrm{ch}}(x)$ in Eq.~\eqref{eq:B_chiral_reference},
it is a known voltage function at fixed
$\Delta$ and is independent of $\theta$. The sum is
\begin{align}
 R_{\dd}(x,0)+R_{\uu}(x,0)
 ={}&\frac{1-\cos(\pi\Delta)\cos\theta}
           {\sin^2(\pi\Delta)}R_\Delta^{\mathrm{ch}}(x)
 \nonumber\\
 &+[\cos\theta-\cos(\pi\Delta)]W_\Delta(x).
 \label{eq:III_selected_sum}
\end{align}
Thus the sum is linear in $\cos\theta$, while the difference is
proportional to $\sin\theta$. With the common normalization fixed,
the pair determines the phase wherever the corresponding coefficients
are nonzero. This is useful in particular for $\Delta>1/2$, when the
allowed interval $|\theta|\leq\pi\Delta$ can contain different angles
with the same sine. The inferred directional weights are then
\begin{equation}
 \delta_\pm=\frac12\left(\Delta\pm\frac{\theta}{\pi}\right).
 \label{eq:III_inferred_weights}
\end{equation}

\begin{figure}[tbp]
 \centering
 \includegraphics[width=\columnwidth]{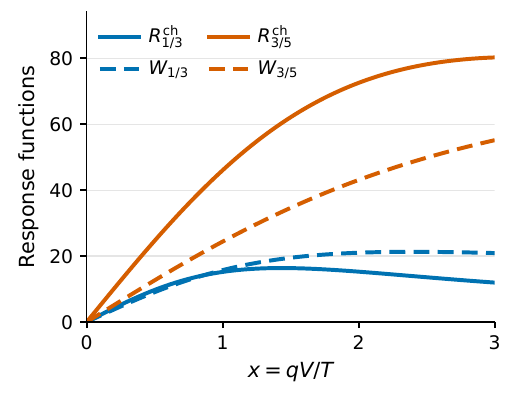}
 \caption{Voltage functions for selected-species spectroscopy in the
 unresolved-flight limit. Solid curves show
 $R_\Delta^{\mathrm{ch}}(x)$, Eq.~\eqref{eq:B_chiral_reference}; dashed
 curves show $W_\Delta(x)$, Eq.~\eqref{eq:B_common_waveform}.
 Color specifies the QPC scaling dimension $\Delta$.
 These are the two functions entering
 Eqs.~\eqref{eq:III_selected_difference} and
 \eqref{eq:III_selected_sum}; the physical currents include their
 statistical coefficients and the factor $(qT/\hbar)p_Ap_B$.
 Their absolute dimensionless normalization is retained.}
 \label{fig:generic_functions}
\end{figure}

Figure~\ref{fig:generic_functions} shows the two voltage functions
for $\Delta=1/3$ and $3/5$, with the normalization used in the current
formulas. A fit over a finite bias range can test whether the current
difference and sum are described by the same statistical angle. For a purely
downstream vertex, $\theta=\pi\Delta$ and the coefficient of $W_\Delta$
vanishes.

Equivalently, both voltage curves can be fitted to these response
functions using the locally determined $\Delta$ and a common
$\theta$. If the two known voltage functions in
Eq.~\eqref{eq:III_selected_sum} are distinguishable over the measured
range, their relative weights can also constrain the common
normalization. In strict linear response these odd functions reduce
to their slopes times $x$, so this additional determination from the
voltage shapes is lost. Locally calibrated directional slopes can
still contain statistical information.

At large positive bias, $x=qV/T\gg1$, the injector sets a short
interval of order $\hbar/(qV)$, while the unbiased detector retains
correlations over the thermal time $\hbar/T$. To connect this limit
to the difference and sum above, start with the two reference
functions. Appendix~\ref{app:unresolved_response} gives, for fixed
$0<\Delta<1$,
\begin{equation}
 \begin{aligned}
 R_\Delta^{\mathrm{ch}}(x)
 &=a_\Delta\sin(2\pi\Delta)x^{2\Delta-1}
   +o(x^{2\Delta-1}),\\
 W_\Delta(x)
 &=\frac{2a_\Delta}{\sin(\pi\Delta)}x^{2\Delta-1}
   +o(x^{2\Delta-1}),
 \end{aligned}
 \label{eq:III_high_bias_references}
\end{equation}
where the positive coefficient $a_\Delta$ is defined in
Eq.~\eqref{eq:B_high_bias_coefficient}. For $\Delta\ne1/2$,
both functions have the same leading voltage power. Substitution
into Eqs.~\eqref{eq:III_selected_difference} and
\eqref{eq:III_selected_sum} gives the leading difference
$2a_\Delta\cos(\pi\Delta)\sin\theta\,x^{2\Delta-1}$ and sum
$2a_\Delta\sin(\pi\Delta)\cos\theta\,x^{2\Delta-1}$.
The individual responses therefore become
\begin{equation}
 \begin{aligned}
 R_{\dd}(x,0)
 &=a_\Delta\sin(\pi\Delta+\theta)x^{2\Delta-1}
   +o(x^{2\Delta-1}),\\
 R_{\uu}(x,0)
 &=a_\Delta\sin(\pi\Delta-\theta)x^{2\Delta-1}
   +o(x^{2\Delta-1}).
 \end{aligned}
 \label{eq:III_high_bias_currents}
\end{equation}

With fixed bare contact amplitudes,
$p_Ap_B\propto T^{4\Delta-4}$, so a nonzero leading coefficient
gives the following scaling for either measured current:
\begin{equation}
 I^{(4)}\propto
 \operatorname{sgn}(V)|qV|^{2\Delta-1}T^{2\Delta-2}.
 \label{eq:III_high_bias_scaling}
\end{equation}
The remaining thermal power comes from the unbiased detector.
For a purely downstream excitation, the large-bias law agrees with
the dilute-beam result~\cite{KaneFisher2003,LeeHanSim2019,Schiller2023}.
With counterpropagating modes, Eq.~\eqref{eq:III_high_bias_currents}
instead involves the exchange factors for the individual propagation
directions.
The voltage power provides a test of $\Delta$, although the
approach to this limit can be slow. For example, numerical evaluation
of the unresolved responses for $\Delta=3/5$ and $\theta=-\pi/5$
shows that even at $x=100$ the downstream and upstream functions
differ from their leading terms by approximately $18\%$ and $78\%$,
respectively, relative to those terms. For determining $\theta$, it
is therefore preferable to use the full voltage functions.
At $\Delta=1/2$ the two leading directional responses are equal;
their difference is governed by Eq.~\eqref{eq:B_half_chiral_asymptote}.
If a sine coefficient in Eq.~\eqref{eq:III_high_bias_currents}
vanishes, the first nonzero term of that current requires the next
asymptotic order; the cancellation alone does not establish an exact
zero current. In Sec.~\ref{sec:flight_structure} we also show that the
displayed leading term, when nonzero, is unchanged at fixed finite
flight time [Eq.~\eqref{eq:IV_full_high_bias}]. Its validity window is
discussed in Sec.~\ref{sec:flight_window}.

If the selected vertex has $\delta_-=0$, it couples only to downstream
propagation. Injection at $B$ cannot change the state incident on the
upstream detector $A$, which retains its equilibrium zero-current
response. This causal null persists at finite ballistic separation
within the local model. It concerns the modes participating in the
selected vertex; other edge modes need not be excited by that vertex.
The separately regulated free-electron reference has
$R_{\dd}^{\mathrm{free}}(x)=8\pi^3x$ and
$R_{\uu}^{\mathrm{free}}(x)=0$; its scattering normalization is given
in Appendix~\ref{app:unresolved_response}. The magnitude and voltage
dependence of the two currents, together with the local calibration,
distinguish quasiparticle correlations from the existence of a
downstream signal alone.

\subsection{Two tunneling components at \texorpdfstring{$\nu=2/3$}{nu=2/3}}
\label{sec:KFP_components}

The KFP edge provides a concrete example in which local and remote
measurements resolve different properties of a mixture. In the common
charge--neutral basis, its two charge-$e/3$ annihilation operators are
\begin{equation}
 \cV_{\pm,a}
 =:\exp\!\left[\ii\left(
       \frac{\phi_{ac}}{\sqrt6}
       \mathbin{\pm}\frac{\phi_{an}}{\sqrt2}\right)\right]:.
 \label{eq:III_KFP_vertices}
\end{equation}
Their two-point functions contain the same squared coefficients,
$1/6$ and $1/2$, and both have local exponent $\Delta=2/3$.
We restrict the analysis to this charge-$e/3$ doublet.
First consider transfers that preserve the component index at each
contact in a common basis. A local current then determines only the
total strength
\begin{equation}
 P_\alpha=p_{\alpha,+}+p_{\alpha,-},
 \qquad \alpha=A,B,
 \label{eq:III_total_strengths}
\end{equation}
through the same function $f_{2/3}$ in
Eq.~\eqref{eq:A_local_function}, shown in Fig.~\ref{fig:local_function}.

The mixed fourth-order current contains a tunneling pair at each QPC,
joined by a four-point function on $C_1$. The product of their neutral
coefficients is $+1/2$ for the same component and $-1/2$ for opposite
components, while the charge-mode product is $1/6$ in both cases.
These products change both the exchange factors and the correlations
between the contacts. The local exponent remains $2/3$ throughout.
This is why the remote current distinguishes components that have
identical local current--voltage curves.

Write $R_r^{\mathrm s}(x,\zeta)$ and
$R_r^{\mathrm o}(x,\zeta)$ for the same- and opposite-component
responses, with $r=\dd,\uu$. Global interchange of the two neutral
components leaves each response unchanged. Their explicit unresolved
forms are given in Eqs.~\eqref{eq:B_KFP_same_down}--\eqref{eq:B_KFP_opposite_up}.
For the species-preserving case, define
\begin{equation}
 \eta_\alpha=\frac{p_{\alpha,+}-p_{\alpha,-}}{P_\alpha},
 \qquad \kappa=\eta_A\eta_B.
 \label{eq:III_component_selectivity}
\end{equation}
The strengths of the two pair contributions are
\begin{equation}
 \begin{aligned}
 p_{A,+}p_{B,+}+p_{A,-}p_{B,-}
 &=\tfrac12P_AP_B(1+\kappa),\\
 p_{A,+}p_{B,-}+p_{A,-}p_{B,+}
 &=\tfrac12P_AP_B(1-\kappa).
 \end{aligned}
 \label{eq:III_pair_weights}
\end{equation}
It follows that
\begin{equation}
 \begin{aligned}
 R_r(x,\zeta;\kappa)
 ={}&\frac{1+\kappa}{2}R_r^{\mathrm s}(x,\zeta)\\
 &+\frac{1-\kappa}{2}R_r^{\mathrm o}(x,\zeta),
 \qquad r=\dd,\uu,
 \end{aligned}
 \label{eq:III_mixture}
\end{equation}
and the physical currents are
\begin{align}
 I_{2\leftarrow0}^{(4)}
 &=\frac{qT}{\hbar}P_AP_B R_{\dd}(x,\zeta;\kappa),
 \label{eq:III_mixed_down}\\
 I_{0\leftarrow2}^{(4)}
 &=\frac{qT}{\hbar}P_AP_B R_{\uu}(x,\zeta;\kappa).
 \label{eq:III_mixed_up}
\end{align}
The same two functions suffice even if a QPC converts one
component into a coherent superposition of the two. To see this,
let $\bm\Gamma_A$ and $\bm\Gamma_B$ be complex $2\times2$ tunneling
matrices, whose rows and columns label the arriving and departing
components, respectively, in the orientation of Eq.~\eqref{eq:II_links}.
The total strengths $P_\alpha$ now follow from
Eq.~\eqref{eq:II_contact_strengths} with $|\Gamma_\alpha|^2$ replaced by
$\operatorname{Tr}(\bm\Gamma_\alpha^\dagger\bm\Gamma_\alpha)$.
For two nonzero contact strengths, define the normalized positive
matrices acting on the doublet on the shared edge $C_1$,
\begin{equation}
 \begin{aligned}
 \rho_A&=\frac{\bm\Gamma_A\bm\Gamma_A^\dagger}
 {\operatorname{Tr}(\bm\Gamma_A\bm\Gamma_A^\dagger)},\\
 \rho_B&=\frac{\bm\Gamma_B^\dagger\bm\Gamma_B}
 {\operatorname{Tr}(\bm\Gamma_B^\dagger\bm\Gamma_B)} .
 \end{aligned}
 \label{eq:III_coherent_matrices}
\end{equation}
At the $SU(2)$-symmetric KFP fixed point~\cite{Kane1994}, the four-point functions of
the doublet obey an identity that reduces the coherent contribution
to a combination of the same- and opposite-component responses
(see Appendix~\ref{app:KFP_components}). As a result,
Eq.~\eqref{eq:III_mixture} remains valid with one generalized parameter,
\begin{equation}
 \kappa=2\operatorname{Tr}(\rho_A\rho_B)-1
       =\bm\eta_A\cdot\bm\eta_B ,
 \label{eq:III_coherent_kappa}
\end{equation}
where $\rho_\alpha=(\mathbf 1+\bm\eta_\alpha\cdot\bm\sigma)/2$,
$\bm\sigma$ denotes the Pauli matrices, and $|\bm\eta_\alpha|\le1$.
Thus $\kappa$ measures the overlap of the two contact polarizations
on the common edge. Static neutral rotations along this edge can be
absorbed in the contact matrices by expressing them in the same
transported basis. For diagonal matrices in that basis,
$\bm\eta_\alpha=\eta_\alpha\hat{\bm z}$ and
Eq.~\eqref{eq:III_component_selectivity} is recovered.

The effective weights $(1\pm\kappa)/2$ remain nonnegative. They
multiply the same two known response functions rather than requiring
a separate fit of the coherent contributions. This reduction holds
also at finite ballistic propagation time within the ideal KFP model;
its use for joint fits assumes that the contact strengths and
polarizations remain fixed during the voltage scan and source reversal.

\begin{figure*}[t]
 \centering
 \includegraphics[width=\textwidth]{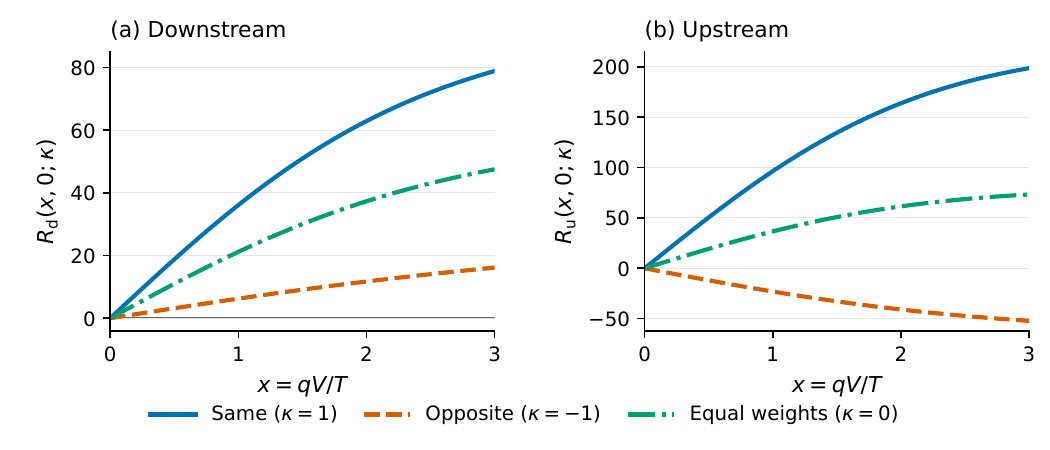}
 \caption{Unresolved directional response of the KFP doublet at
 $\nu=2/3$. (a) Downstream and (b) upstream current functions at
 $\zeta=0$, with the normalization of
 Eqs.~\eqref{eq:III_mixed_down} and \eqref{eq:III_mixed_up}.
 Solid and dashed curves correspond to the same and opposite neutral
 components at the two QPCs; dash-dotted curves show their equal-weight
 average, $\kappa=0$. The two vertical scales differ. The signed
 component responses provide the known functions used in the joint
 fit of Eq.~\eqref{eq:III_mixture_fit}. Equal aggregate weights do not
 require both contacts to be individually balanced.}
 \label{fig:unresolved_mixture}
\end{figure*}

\subsection{Determining the mixture parameter}
\label{sec:current_information}

Figure~\ref{fig:unresolved_mixture} shows the two component responses in
the unresolved limit and their equal-weight average. Both downstream
contributions are positive at nonzero positive bias in the displayed
interval, whereas the two
upstream contributions have opposite signs. Their different
directional weights make a joint measurement sensitive to the mixture,
even when the overall current scale is unknown.

At fixed temperature, fit the two signed voltage curves as
\begin{equation}
 \begin{aligned}
 I_{2\leftarrow0}^{(4)}
 &=aR_{\dd}^{\mathrm s}(x,0)+bR_{\dd}^{\mathrm o}(x,0),\\
 I_{0\leftarrow2}^{(4)}
 &=aR_{\uu}^{\mathrm s}(x,0)+bR_{\uu}^{\mathrm o}(x,0),
 \end{aligned}
 \label{eq:III_mixture_fit}
\end{equation}
using the same nonnegative coefficients $a,b$ for both preparations.
The four fitting functions are specified in
Eqs.~\eqref{eq:B_KFP_same_down}--\eqref{eq:B_KFP_opposite_up}.
Their signs must be retained in the fit. The fitted weights give
\begin{equation}
 \kappa=\frac{a-b}{a+b},
 \qquad
 a+b=\frac{qT}{\hbar}P_AP_B.
 \label{eq:III_fit_parameters}
\end{equation}
Thus a two-coefficient linear fit determines the mixture parameter
and the common amplitude. If $P_A$ and $P_B$ are independently
calibrated, only $\kappa$ remains unknown. The relative gain of the
two current readouts must be calibrated in either procedure.

The two component-current vectors are linearly independent at
$x=1$, as the values in Table~\ref{tab:KFP_component_responses} show.
An ideal pair of measurements at that bias already separates their
weights within this model; a voltage scan supplies additional
constraints and checks whether the same weights describe the full
curves. The alternative current ratio is
\begin{equation}
 \frac{I_{0\leftarrow2}^{(4)}}{I_{2\leftarrow0}^{(4)}}
 =\frac{R_{\uu}(x,0;\kappa)}
        {R_{\dd}(x,0;\kappa)},
 \label{eq:III_directional_ratio}
\end{equation}
where the denominator must be nonzero. At $x=1$ it changes from
approximately $2.669$ for a selected same-component pair to $1.731$
for $\kappa=0$. At zero bias both currents vanish, and the analogous
comparison uses the conductance ratio $G_{02}/G_{20}$.

The inferred parameter is the polarization overlap $\kappa$, not
the individual contact polarizations. In particular, $\kappa=0$
means equal effective same/opposite weights. It can result from an
unpolarized contact or from orthogonal polarization vectors, and
does not by itself establish the absence of coherence.
The component charges, dimensions and exchange properties in this
example are fixed by the specified KFP theory. The fit determines the
relative weights of the two responses; it does not reconstruct
arbitrary unknown species or their statistical phases from a single
mixture.

The leading large-bias currents alone do not separate the mixture
weights. For the two KFP pair sectors, Appendix~\ref{app:KFP_components}
gives the same downstream term proportional to $x^{1/3}$, whereas
both upstream coefficients at that order vanish. The information
about $\kappa$ is then in the subleading terms or in the distinct
finite-bias curves used in Eq.~\eqref{eq:III_mixture_fit}.

\subsection{Comparison with central injection}
\label{sec:central_comparison}

The central-source preparation in Table~\ref{tab:bias_preparations}
provides complementary measurements with the same two contacts. Both
QPCs are biased, so the two outer currents contain direct local
contributions as well as a term proportional to $p_Ap_B$. Subtracting
the second-order currents alone does not isolate this term: local
fourth-order contributions remain.

For one selected species, at fixed reservoir voltages $(0,V,0)$,
the mixed contribution can instead be obtained by comparing contact
settings,
\begin{equation}
 \begin{aligned}
 \mathcal I_b^{AB}
 ={}&I_b(p_A,p_B)-I_b(p_A,0)\\
    &-I_b(0,p_B)+I_b(0,0),
 \qquad b=0,2.
 \end{aligned}
 \label{eq:III_central_extraction}
\end{equation}
Here $I_b(0,0)=0$ with our definition of the excess current.
The four measurements remove every isolated-contact contribution
through fourth order and retain the mixed current, up to
$O(\Gamma^6)$. This comparison requires that switching one contact
leave the other contact and the edge parameters unchanged; for a
mixture, its contact polarizations must also remain fixed.

For a selected species in the unresolved limit, the central mixed
difference $\mathcal I_2^{AB}-\mathcal I_0^{AB}$ contains the same
factor $\sin\theta/\sin(\pi\Delta)$ as
Eq.~\eqref{eq:III_selected_difference}, multiplying the chiral
response for the central bias configuration. The ratio of the central
and remote mixed differences therefore cancels both this angular
factor and the common contact normalization, when the denominator
is nonzero. It tests their different voltage dependence; it does not
supply another independent angular factor. The remote preparation
has the practical advantage that an isolated unbiased detector
contributes no local mean current, so its leading measured signal
already has the desired mixed order.

The unresolved responses establish the information available about
the directional weights and the specified mixture. Finite propagation
can change these curves and can imitate a change of the inferred
parameters. The next section includes propagation in the full
response: first for the statistical angle of a selected species,
then for the composition of the KFP doublet. Unknown relative delays
are included as additional fit parameters.

% RI-006, Section IV, integrated reading draft v3, 15 December 2026.
% Individual leading corrections and their high-bias scaling added.
\section{Spectroscopy at finite flight time}
\label{sec:finite_flight}

Section~\ref{sec:directional_response} identifies the statistical
information carried by the two directional currents when propagation
times are unresolved. In that limit the current functions do not
require the mode velocities. Whether this approximation is accurate
depends on the edge state, the contact separation, and the voltage
and temperature range. When propagation changes the measured curves
appreciably, we can still determine the statistical parameters by
fitting the complete response, including the unknown flight time.
We first describe this procedure and then identify simpler
measurements in two limiting regimes: when the leading flight
correction is small and, for the KFP doublet, when the two propagation
times are well resolved. All these results use the fourth-order
tunneling current.

\subsection{Propagation times and limiting behavior}
\label{sec:flight_structure}

In the two-mode correlator of
Eq.~\eqref{eq:II_two_mode_correlator}, the downstream charge and
upstream neutral fronts occur at $t=t_c$ and $t=-t_n$.
Their separation is the relative delay $t_*=t_c+t_n$, rather than the
time taken by either mode alone. In the stationary local model, the
complete remote currents depend on this relative delay through
$\zeta=Tt_*/\hbar$. Appendix~\ref{app:finite_flight} gives their
explicit integral representation at finite $\zeta$, including the
different mode products for the KFP components. The same integrals
give the differential conductances by differentiation with respect
to $x=qV/T$.

The approach to the unresolved limit is generally nonanalytic.
For one selected nonchiral vertex, with $\delta_\pm>0$ and
$0<\Delta<1$, define
\begin{equation}
 \delta R_r(x,\zeta)=R_r(x,\zeta)-R_r(x,0),
 \qquad r=\dd,\uu.
 \label{eq:IV_flight_difference}
\end{equation}
At fixed $x$, the leading correction is proportional to
$\zeta^{1-\Delta}$; its coefficient is given in
Eq.~\eqref{eq:C_selected_correction}.
This fractional power comes from intervals in which tunneling events
approach the separated singular fronts of the correlation function.
Changing their separation changes the contribution of these
intervals. A Taylor expansion in the delay under the time integrals
misses this contribution.

\begin{figure*}[t]
 \centering
 \includegraphics[width=\textwidth]{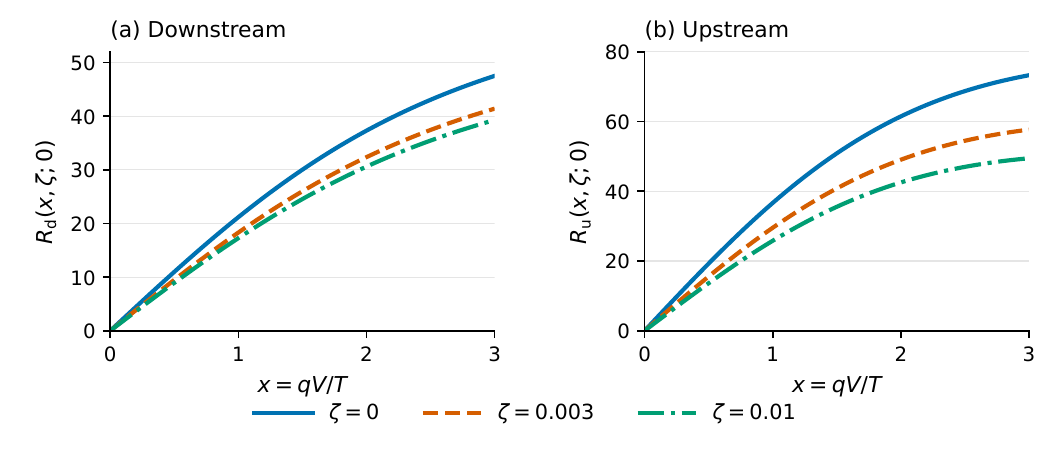}
 \caption{Full fourth-order remote-current functions for the KFP
 doublet with $\kappa=0$, at the indicated relative flight times.
 (a) Downstream and (b) upstream responses. The physical currents
 are $(qT/\hbar)P_AP_B$ times the plotted functions, with
 $x=qV/T$ and $\zeta=Tt_*/\hbar$.
 The curves are obtained by numerical integration of
 Eq.~\eqref{eq:C_full_kernel}, including the same- and
 opposite-component contributions in Eq.~\eqref{eq:III_mixture}.
 No leading-flight approximation is used. Even the displayed small
 values of $\zeta$ substantially modify the currents.}
 \label{fig:finite_flight}
\end{figure*}

For $\Delta=2/3$, the leading power is a cube root. Small
$\zeta$ therefore need not imply a comparably small change of the
current. To show its size, we evaluate the full time integrals in
Eq.~\eqref{eq:C_full_kernel} numerically for the two KFP component
pairs and combine them according to Eq.~\eqref{eq:III_mixture}.
Figure~\ref{fig:finite_flight} shows the resulting current functions
for $\kappa=0$. At $x=1$, increasing $\zeta$ from zero to $0.01$
changes $(R_{\dd},R_{\uu})$ from approximately
$(21.17,36.65)$ to $(17.27,25.81)$, reductions of about $18\%$ and
$30\%$. Both $\zeta$ and $|x|\zeta$ are small in this example.
The two currents nevertheless change differently, so the propagation
dependence also survives in their ratio.

There is also a useful simplification at large bias, even when the
propagation time is not short on the voltage scale. In
Appendix~\ref{app:finite_flight} we show that the full currents at
fixed $\zeta$ have the same leading large-$x$ terms as
Eq.~\eqref{eq:III_high_bias_currents}:
\begin{equation}
 \begin{aligned}
 R_{\dd}(x,\zeta)
 &=a_\Delta\sin(2\pi\delta_+)x^{2\Delta-1}
      +o(x^{2\Delta-1}),\\
 R_{\uu}(x,\zeta)
 &=a_\Delta\sin(2\pi\delta_-)x^{2\Delta-1}
      +o(x^{2\Delta-1}).
 \end{aligned}
 \label{eq:IV_full_high_bias}
\end{equation}
The same leading terms hold as $x\to\infty$ when $\zeta\to0$
at fixed $x\zeta=qVt_*/\hbar$. The leading contribution comes
from two injector events separated by a time of order $\hbar/(qV)$,
much shorter than the thermal
correlation time of the detector. In the ideal ballistic model,
translation of either mode's correlation in time does not change
this contribution. In particular, the scaling law
\eqref{eq:III_high_bias_scaling} does not require the flight time
to be unresolved. This is an asymptotic result, not independence
of the full voltage curves from the delay. A related result for the
large-bias ratio of excess noise to current with a reconstructed edge
was obtained in Ref.~\cite{LeeHanSim2019}. The approach to the
asymptote can be slow, and if a displayed sine vanishes, the
remaining current need not be flight independent. For instance,
the leading upstream term of either KFP pair vanishes since its
upstream mutual weight is $\pm1/2$. Propagation with dispersion,
attenuation or equilibration, beyond our edge model, can modify
the result, particularly over long distances or at high energies.

\subsection{Fitting the full currents of a selected quasiparticle}
\label{sec:finite_selected}

Suppose the same quasiparticle dominates tunneling at both contacts.
We determine its statistical angle by fitting the two measured
voltage curves to
\begin{align}
 I_{2\leftarrow0}^{(4)}
 &=\frac{qT}{\hbar}p_A(T)p_B(T)
    R_{\dd}(x,\zeta;\Delta,\theta),\nonumber\\
 I_{0\leftarrow2}^{(4)}
 &=\frac{qT}{\hbar}p_A(T)p_B(T)
    R_{\uu}(x,\zeta;\Delta,\theta).
 \label{eq:IV_selected_full_fit}
\end{align}
The functions $R_r$ are calculated from the full finite-flight
integral in Eq.~\eqref{eq:C_full_kernel}. This expression does not
require $\zeta\ll1$ or $|x|\zeta\ll1$; the weak-tunneling and
edge-model conditions of Sec.~\ref{sec:validity} still apply.
With $q$ specified and $\Delta,p_A,p_B$ determined by local
measurements, the unknowns shared by the two curves are $\theta$
and $t_*$. If the delay is known independently, only the angle
needs to be fitted. If the contact strengths are not calibrated,
the common factor $(qT/\hbar)p_Ap_B$ is an additional fit parameter.
The relative gain of the two readouts must be known in either case.
The unresolved current need not be subtracted first: it depends on
the same unknown angle and is already included in the full function.

A single current ratio at one voltage and temperature gives only one
relation between $\theta$ and $t_*$. Measuring both voltage curves
provides additional information, provided that changing the angle and
changing the delay do not produce indistinguishable changes over the
measured range. The delay determined in this two-mode model is
$t_c+t_n$; the two mode velocities are not determined separately.

We test this fitting procedure by simulating a measurement with known
parameters. For $\Delta=3/5$, $\delta_+=1/5$, $\delta_-=2/5$,
and $\zeta=0.008$, we evaluate Eq.~\eqref{eq:C_full_kernel}
numerically at $x=0.15,0.45,0.85,1.5,2.7$.
We then treat these calculated currents as measured data and fit
both directions with $\theta$ and $\zeta$ left unknown.
With the common normalization fixed, the fit gives
$\theta/\pi=-0.2000$ and $\zeta=0.00800$, recovering the input
angle $-\pi/5$ and delay to numerical accuracy.\footnote{No random
measurement errors are added to the calculated currents in the fitting
examples in this section. These examples test recovery of known
parameters within the chosen edge theory; they do not estimate the
precision of an experiment.}
Thus the two curves distinguish the angle and delay in this example.
Allowing the overall current scale to vary makes their effects harder
to distinguish in a local sensitivity check, illustrating the value
of an independent local calibration.

A temperature scan must also specify how the voltage is varied.
At fixed $V$, both arguments of the response change, while
\begin{equation}
 x\zeta=\frac{qVt_*}{\hbar}
 \label{eq:IV_temperature_trajectory}
\end{equation}
is constant. Cooling therefore does not by itself ensure the
voltage condition $|x|\zeta\ll1$ for unresolved propagation.
For fixed bare contact amplitudes,
Eq.~\eqref{eq:II_contact_strengths} gives
$p_Ap_B\propto T^{4\Delta-4}$, and the explicit current prefactor
in Eq.~\eqref{eq:IV_selected_full_fit} scales as $T^{4\Delta-3}$.
Alternatively, local calibration at each temperature can supply the
contact strengths. The same edge parameters and physical delay are
assumed throughout the fitted interval.

If $V$ is varied proportionally to $T$, $x$ stays fixed and the
temperature dependence of $I_r^{(4)}/T^{4\Delta-3}$ probes the flight
dependence directly for fixed bare amplitudes. Here $I_{\dd}=I_{2\leftarrow0}$
and $I_{\uu}=I_{0\leftarrow2}$.
This is another way to measure the full response: its voltage argument
is held fixed while its propagation argument changes with temperature.

\subsection{Leading flight-time correction and statistical inference}
\label{sec:short_flight_phase}

When the flight correction is small and its leading power describes
it accurately, there is a simpler way to obtain the statistical angle.
For one selected nonchiral quasiparticle, Eq.~\eqref{eq:C_selected_correction}
gives the individual corrections at fixed $x$:
\begin{equation}
 \begin{aligned}
 \delta R_{\dd}
 &=\mathcal C_{\Delta,\theta}(x)\sin(\pi\delta_+)
   \zeta^{1-\Delta}+o(\zeta^{1-\Delta}),\\
 \delta R_{\uu}
 &=\mathcal C_{\Delta,\theta}(x)\sin(\pi\delta_-)
   \zeta^{1-\Delta}+o(\zeta^{1-\Delta}).
 \end{aligned}
 \label{eq:IV_individual_corrections}
\end{equation}
The common coefficient $\mathcal C_{\Delta,\theta}(x)$ is
proportional to the thermal integral $J_\Delta(x)$ defined in
Eq.~\eqref{eq:C_short_integral}; its normalization is given in
Eq.~\eqref{eq:C_short_coefficient}. Thus the two corrections have
the same voltage dependence and flight-time power. Only their
displayed sine factors differ. Taking the ratio cancels the common
coefficient and the flight time. At a bias where the leading
coefficients are nonzero,
\begin{equation}
 \rho_f\equiv\lim_{\zeta\to0}
 \frac{\delta R_{\uu}(x,\zeta)}{\delta R_{\dd}(x,\zeta)}
 =\frac{\sin(\pi\delta_-)}{\sin(\pi\delta_+)}.
 \label{eq:IV_correction_ratio}
\end{equation}
Using $\delta_\pm=(\Delta\pm\theta/\pi)/2$ then gives
\begin{equation}
 \tan\frac{\theta}{2}
 =\tan\frac{\pi\Delta}{2}\,
   \frac{1-\rho_f}{1+\rho_f}.
 \label{eq:IV_phase_from_corrections}
\end{equation}
This determines $\theta$ once $\Delta$ is known. In the corresponding
ratio of measured current corrections, the common contact factor
also cancels. The leading flight dependence can therefore supply
the statistical angle without knowing the mode velocities or the
absolute current normalization, provided the relative readout gain
is calibrated.

One way to extract the two correction coefficients is the fixed-$x$
temperature scan described above. For fixed bare contact amplitudes,
fit each curve $I_r^{(4)}/T^{4\Delta-3}$ to a constant plus a term
proportional to $T^{1-\Delta}$. The ratio of the two fitted
temperature coefficients gives $\rho_f$. The constants are fitted
at the same time, so an independently known unresolved current is
not needed. This procedure requires a window where the flight
correction is small compared with the nonzero unresolved current
and the higher powers of $\zeta$ are negligible. When the propagation
effect is appreciable, use the full functions in
Eq.~\eqref{eq:IV_selected_full_fit} instead of this leading-power fit.

The same coefficient predicts how the individual corrections vary
at large voltage. Write $E=qV>0$. The physical correction is
$\delta I_r=(qT/\hbar)p_Ap_B\delta R_r$. At fixed bare contact
amplitudes, its leading term is therefore proportional to
$t_*^{1-\Delta}T^{3\Delta-2}J_\Delta(E/T)$, with the remaining
factors fixed by the contacts and directional weights.
Table~\ref{tab:high_bias_flight} gives the resulting leading
large-bias powers. Appendix~\ref{app:finite_flight} derives them from
the two time intervals in $J_\Delta(x)$. For $\Delta<1/2$, one
interval remains of thermal size; for $\Delta>1/2$, both leading intervals are of
order $\hbar/E$. Their boundary gives the logarithm at $\Delta=1/2$.

\begin{table}[!htbp]
 \caption{Voltage and temperature dependence of the leading
 small-flight current correction in the overlap range
 $1\ll E/T\ll1/\zeta$, with $E=qV>0$.
 A common factor $t_*^{1-\Delta}$ and constants determined by the
 fixed bare contact amplitudes and directional weights are omitted.
 The coefficients are given in Appendix~\ref{app:finite_flight}.
 The propagation and injection conditions are stated in
 Sec.~\ref{sec:flight_window}.}
 \label{tab:high_bias_flight}
 \begin{ruledtabular}
 \begin{tabular}{lc}
 Range & Leading dependence \\
 \hline
 $0<\Delta<1/2$ & $E^{\Delta-1}T^{2\Delta-1}$ \\
 $\Delta=1/2$ & $E^{-1/2}\ln(E/T)$ \\
 $1/2<\Delta<1$ & $E^{3\Delta-2}$ \\
 \end{tabular}
 \end{ruledtabular}
\end{table}

These are large-bias limits of the coefficient of the leading
small-$\zeta$ term in Eq.~\eqref{eq:IV_individual_corrections}.
The other time region can remain appreciable at finite bias,
especially near $\Delta=1/2$. Equation~\eqref{eq:C_J_high_bias}
retains both contributions, while the integral in
Eq.~\eqref{eq:C_short_integral} gives the full voltage dependence.
Using the table for measured currents requires
$1\ll x\ll1/\zeta$ and that the higher flight-time terms remain small
in the chosen voltage range. This is a more restrictive condition
than that for the leading asymptote of the full currents,
Eq.~\eqref{eq:IV_full_high_bias}. The ratio in
Eq.~\eqref{eq:IV_correction_ratio} applies at any bias where its
leading coefficients are nonzero; its use does not require the
large-bias approximation.

For a quasiparticle that does not excite the upstream neutral mode,
$\delta_-=0$. Injection at the downstream contact cannot then change
the state incident on the upstream detector. Its current remains zero,
and the downstream stationary current has no flight correction in
this model. Both correction coefficients vanish, so their ratio
cannot be used in this case.

\subsection{Finite-flight inference for the KFP mixture}
\label{sec:finite_mixture}

For the specified KFP doublet, the component statistics and local
dimension are fixed, while the unknown mixture parameter is the
overlap $\kappa$ introduced in Eq.~\eqref{eq:III_coherent_kappa}.
Equation~\eqref{eq:III_mixture} remains valid at finite flight time.
Both signed currents are therefore fitted with the same $\kappa$
and $t_*$, using the full component functions from
Appendix~\ref{app:finite_flight}. This assumes that the normalized
contact matrices and their relative neutral polarization are unchanged
during source reversal and the combined voltage or temperature scan.
In the common-basis case these measurements continue to determine
$\kappa=\eta_A\eta_B$, not the two selectivities separately.

The two pair sectors approach the unresolved limit differently.
For the same component, the leading corrections obey
$\delta R_{\uu}^{\mathrm s}=2\delta R_{\dd}^{\mathrm s}$ and scale as
$\zeta^{1/3}$, as shown in Eq.~\eqref{eq:C_KFP_same_correction}.
The opposite-component sector starts at the higher order
$\zeta^{2/3}$; its potential leading logarithm cancels on the
remote bias preparation. Thus, whenever the same-component weight is
nonzero, the leading correction ratio of the mixture is $2$ and
does not determine $\kappa$. Its extraction requires the additional
information in the full current functions.

In the range $1\ll x\ll1/\zeta$, $J_{2/3}$ tends to a constant
with an $x^{-1/3}$
approach, as given in Eq.~\eqref{eq:C_J_KFP_limit}.
The leading same-component correction to the physical current thus
approaches a bias-independent value proportional to $t_*^{1/3}$,
multiplied in the mixture by $(1+\kappa)/2$. This describes the
cube-root term; if its weight vanishes, the opposite-component
correction must be retained. The corresponding correction to the
differential conductance comes from the approach to this constant.

A fit that ignores propagation can mistake its effect for a different
mixture. To illustrate this, we again simulate a measurement:
evaluate the full integral in Eq.~\eqref{eq:C_full_kernel} numerically,
combine the two component contributions using
Eq.~\eqref{eq:III_mixture}, and take the resulting currents as data.\footnote{
The short-flight curves and fitting examples in this section cover $|x|\leq3$
and $0\leq\zeta\leq0.03$. The full integral is not restricted to
this interval; fitting measurements outside it requires evaluating
the same integral at the corresponding parameters.}
The input parameters are $\kappa=0$, $\zeta=0.008$, and
$x=0.15,0.45,0.85,1.5,2.7$. We fit both directions with the same
unknown $\kappa$, delay, and overall factor $(qT/\hbar)P_AP_B$.
The full finite-flight functions recover the input parameters to
numerical accuracy. If the fit instead imposes $\zeta=0$, it gives
$\kappa\simeq-0.131$, although its largest residual is only $0.72\%$
of the peak sampled current in the corresponding direction.
A close fit to both curves can therefore coexist with an appreciable
bias in the inferred mixture.

A second temperature helps distinguish these two effects. The mixture
parameter stays the same, whereas a fixed physical delay gives
$\zeta_2/\zeta_1=T_2/T_1$. We therefore repeat the calculated voltage
scan at $T_2=2T_1$, using the same values of $x$ and fitting both
temperatures with common $\kappa$ and $t_*$. We allow the factor
$(qT/\hbar)P_A(T)P_B(T)$ to be fitted separately at each temperature;
at a given temperature it multiplies both directional curves.
In this example, the additional scan reduces the extent to which a
change in $\kappa$ can be compensated by a change in $t_*$. The two
parameters remain strongly correlated, and this calculation does not
predict experimental uncertainties.

\paragraph*{Resolved propagation.}
\label{sec:resolved_flight}
The opposite limit, $\zeta\gg1$ at fixed $x$, offers a particularly
simple measurement of the KFP mixture. Now the relative delay
$t_*=t_c+t_n$ of the oppositely propagating charge and neutral
signals exceeds the thermal correlation time. Their arrivals
are separated on this scale: the shifted cross-contact factors
of the opposite mode cancel from the leading term of the time
integral, as shown in Appendix~\ref{app:finite_flight}.
This separation does not imply a loss of coherence of either
mode. The local tunneling dimension, which includes both modes,
remains unchanged.

For one quasiparticle the directional functions therefore tend to
$F_\Delta(\delta_+;x)$ and $F_\Delta(\delta_-;x)$, respectively.
The function $F_\Delta(c;x)$ is defined by
Eq.~\eqref{eq:C_resolved_response}; it depends on the mutual
correlation weight $c$ in the measured direction and is odd in
that weight. For the KFP doublet the charged mutual product $1/6$
is the same for both component pairs. Their neutral products
$\pm1/2$ have opposite sign. Combining the two pairs according
to Eq.~\eqref{eq:III_mixture} gives
\begin{equation}
 \begin{aligned}
 R_{\dd}(x,\zeta;\kappa)&\longrightarrow
     F_{2/3}(1/6;x),\\
 R_{\uu}(x,\zeta;\kappa)&\longrightarrow
     \kappa F_{2/3}(1/2;x).
 \end{aligned}
 \label{eq:IV_resolved_KFP}
\end{equation}
The downstream current thus becomes independent of the mixture,
whereas the upstream current is proportional to the same overlap
$\kappa$ as in the unresolved and finite-flight regimes. This
directly gives a measurement of $\kappa$ from the signed ratio:
\begin{equation}
 \begin{aligned}
 \kappa&=\lim_{\zeta\to\infty}
        \frac{I_{0\leftarrow2}^{(4)}}{I_{2\leftarrow0}^{(4)}}
        \frac{1}{\rho_\infty(x)},\\
 \rho_\infty(x)&=\frac{F_{2/3}(1/2;x)}{F_{2/3}(1/6;x)}.
 \end{aligned}
 \label{eq:IV_resolved_KFP_ratio}
\end{equation}
Neither the absolute contact strengths nor the flight time need be
fitted once the limit is reached, provided the reference currents
are nonzero and the relative gain of the two readouts is calibrated.

Numerical evaluation of $F_{2/3}$ gives $\rho_\infty(1)\simeq3.0545$.
To illustrate the approach to the resolved limit, we use the full
integral~\eqref{eq:C_full_kernel} at $x=0.5,1,3,6$ and
$\kappa=-1,-1/2,0,1/2,1$. Using the ratio in
Eq.~\eqref{eq:IV_resolved_KFP_ratio} at these finite delays,
the largest absolute errors in the inferred $\kappa$ among these
points are $0.038$, $0.011$, and $0.0030$ for $\zeta=0.5$, $0.75$,
and $1$, respectively. These examples show that the ratio can
approach its limiting form already at moderate $\zeta$.
They are not bounds on the error at other parameters or estimates
of experimental precision.

At fixed $x$, raising the temperature increases $\zeta$, so a
temperature scan offers a way to test whether this limiting form
has been reached. The local edge theory and ballistic propagation
must remain valid throughout such a scan. Attenuation of the neutral
mode between contacts, for example, could reduce the upstream
signal and bias this determination of $\kappa$. Where the resolved
limit is not established, the full finite-flight fit is appropriate.
The ratio determines the overlap, not whether the contact matrices
describe coherent or incoherent mixtures.

\subsection{Measurement window}
\label{sec:flight_window}

The finite-flight change and the unresolved current are both fourth
order in the tunneling amplitudes. A large change between them
therefore does not by itself require a sixth-order calculation.
Indeed, the changes of tens of percent in Fig.~\ref{fig:finite_flight}
can be easier to resolve above higher tunneling orders than a very
small residual.

For $x$ of order unity, the estimate follows directly from the contact
strengths. The retained current contains $p_Ap_B$; an additional pair
of tunneling events at $A$ or $B$ gives factors $p_A^2p_B$ or
$p_Ap_B^2$. Away from a cancellation of the leading current, the
relative sixth-order contribution is therefore parametrically of
order $p_A+p_B$. Resolving a small relative flight correction requires
this additional factor to be smaller than the fractional change being
measured. If the flight change is a sizable fraction of the current,
this comparison is less restrictive. For the KFP mixture the same
estimate uses the total strengths $P_A,P_B$.
The numerical coefficients at sixth order have not been calculated;
this estimate assumes that they are not enhanced in the chosen
measurement range and that the conditions of
Sec.~\ref{sec:validity} hold.

The large-bias laws for the leading small-flight correction in
Table~\ref{tab:high_bias_flight} need an overlap between large bias
and unresolved propagation on the voltage scale:
\begin{equation}
 T\ll q|V|\ll\frac{\hbar}{t_*}.
 \label{eq:IV_high_bias_window}
\end{equation}
The leading large-bias law for the full current,
Eq.~\eqref{eq:IV_full_high_bias}, does not require the upper
voltage bound in Eq.~\eqref{eq:IV_high_bias_window}. In both cases,
the sufficient injection condition of Sec.~\ref{sec:validity},
$\hbar|I_{\mathrm{inj}}|/q\ll T$, must still hold, as must the
low-energy validity of the edge theory.
The preceding power counting applies at $x$ of order unity and does
not determine the higher-order coefficients at large bias. The omitted terms in the bias expansion, and in the short-flight
expansion when used, must remain small over the range chosen for
an asymptotic fit.

Cooling reduces $\zeta$ but increases the relevant contact strengths,
$p_\alpha(T)\propto T^{2\Delta-2}$ for $\Delta<1$. Conversely,
raising $T$ at fixed $x$ favors the resolved-flight limit while
weakening the contacts, as long as the assumed edge theory applies.
The weak-contact and injection conditions of
Sec.~\ref{sec:validity} must therefore hold throughout the measurement
window. Keeping a measurable finite-flight dependence while fitting
the full functions allows spectroscopy without requiring that this
dependence first become negligible.

% RI-006, Section V, second reading draft, 15 December 2026.
\section{Application to three-path interferometry}
\label{sec:interferometer_application}

The nonoscillating currents studied here can help interpret an
interference experiment on the same sample. Adding the third contact
$C$, with amplitude $\Gamma_C=\Gamma_{02}$ for $C_2\to C_0$, gives
the three-path interferometer of Ref.~\cite{Sukhorukov2026}.
That work proposed extracting quasiparticle statistics from the two
drain oscillation amplitudes when propagation times are unresolved.
The finite-separation cubic interference current for three chiral
Laughlin edges has also been studied in Ref.~\cite{Puster2026}.
Finite flight time can change the amplitude ratio. The pairwise measurements
developed above supply the parameters needed to calculate its leading
change and correct the measured amplitudes toward that reference.
Here we retain the interferometer model of Ref.~\cite{Sukhorukov2026}:
a selected tunneling species, or the KFP doublet with
component-preserving transfers in a common species basis at all three
contacts. The more general coherent transfers allowed in the
pairwise spectroscopy are not considered for the interference signal.

\subsection{The interferometric measurement}
\label{sec:AB_measurement_reference}

\begin{figure}[tbp]
 \centering
 \includegraphics[width=\columnwidth]{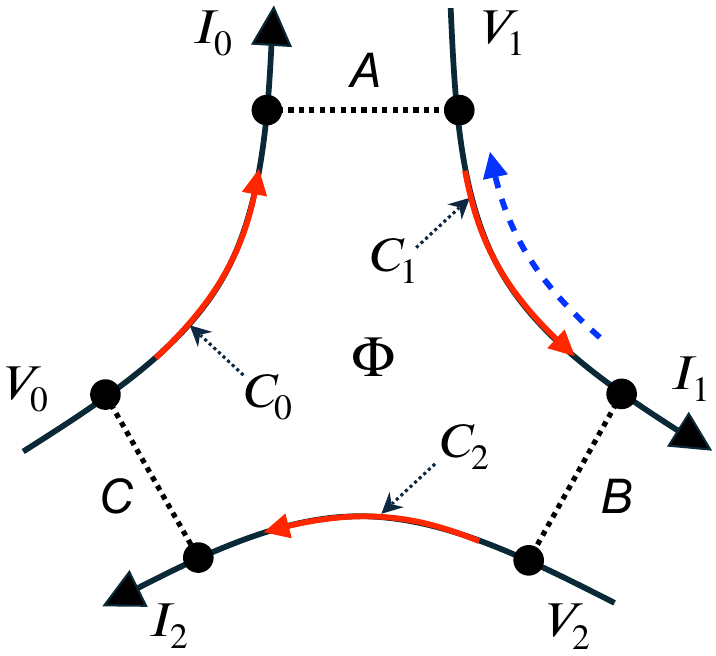}
 \caption{Three-contact device used for pairwise spectroscopy and
 AB interference. Solid curves are the continuous edge sectors $C_a$;
 dashed links are the QPCs $A$, $B$, and $C$. Red arrows show downstream
 electrical propagation, and the dashed blue arrow indicates upstream
 neutral propagation when present. Switching off one QPC gives the
 corresponding pair in Table~\ref{tab:three_pairs}. With all three
 contacts active, the loop encloses the controlled flux $\Phi$.
 For the AB preparation, $V_1=V$ and $V_0=V_2=0$.}
 \label{fig:interferometer}
\end{figure}

Figure~\ref{fig:interferometer} shows the device with all three QPCs
active. Apply $V_1=V$ to the source and keep the drains at
$V_0=V_2=0$. For one tunneling species, write $E=qV$ and retain the
notation of Ref.~\cite{Sukhorukov2026}. The contact product around
$C_0\to C_1\to C_2\to C_0$ is
$\Gamma_{\circlearrowright}=\Gamma_{02}\Gamma_{21}\Gamma_{10}
=|\Gamma_{\circlearrowright}|e^{\ii\varphi_\Gamma}$.
The leading AB contribution to the collected current is cubic in
the tunneling amplitudes:
\begin{equation}
 \begin{aligned}
 I_b^{(3),\mathrm{AB}}(\Phi)
 &=\frac{2q|\Gamma_{\circlearrowright}|}{\hbar^3}
   \operatorname{Re}\!\left[e^{\ii\varphi_{\mathrm{AB}}}
                           \mathcal I_b\right],\\
 \varphi_{\mathrm{AB}}
 &=2\pi\frac qe\frac{\Phi}{\Phi_0}+\varphi_\Gamma,
 \qquad \Phi_0=\frac he.
 \end{aligned}
 \label{eq:V_AB_harmonic}
\end{equation}
Here $\mathcal I_b$ is the reduced complex terminal coefficient of
the previous paper, with units of time squared. Its modulus determines
the measured oscillation amplitude,
\begin{equation}
 A_b=\frac{2q|\Gamma_{\circlearrowright}|}{\hbar^3}
                   |\mathcal I_b|,
 \qquad b=0,2,
 \label{eq:V_AB_normalization}
\end{equation}
and its argument gives the terminal-dependent fringe offset.
The common contact phase is included in $\varphi_{\mathrm{AB}}$,
as in Ref.~\cite{Sukhorukov2026}.

In the unresolved-flight limit, equal drain potentials separate the
two directional responses. The coefficients in this geometry are
\begin{equation}
 \begin{aligned}
 \mathcal I_0^{(0)}&=\alpha^{\dd}F_\Delta^{\dd}(E,0;T),\\
 \mathcal I_2^{(0)}&=e^{\ii\theta}\alpha^{\uu}
                              F_\Delta^{\uu}(E,0;T),
 \end{aligned}
 \label{eq:V_unresolved_coefficients}
\end{equation}
where the superscript $(0)$ denotes unresolved propagation, not
zeroth order in tunneling. The factors defined in the previous paper
are
\begin{equation}
 \begin{aligned}
 \alpha^{\dd}&=e^{-\ii\pi\delta_-}
                   \frac{\sin(\pi\delta_+)}{\sin(\pi\Delta)},\\
 \alpha^{\uu}&=e^{-\ii\pi\delta_+}
                   \frac{\sin(\pi\delta_-)}{\sin(\pi\Delta)}.
 \end{aligned}
 \label{eq:V_directional_factors}
\end{equation}
The thermal response functions $F_\Delta^{\dd,\uu}$ contain the
voltage and temperature dependence. They obey
$F_\Delta^{\uu}=e^{\ii\pi\Delta}(F_\Delta^{\dd})^*$ at the
equal-drain preparation, so their magnitudes are equal. Our $\Delta$
is the same exponent as in that work: the single-edge vertex has
scaling dimension $\Delta/2$, and the QPC transfer has dimension
$\Delta$.

The interferometric measurement then separates two kinds of
information. The voltage dependence of either nonzero amplitude can constrain
$\Delta$ through $|F_\Delta^{\dd}(E,0;T)|$; an additional scaling
test is $A_b^{(0)}(sE,sT)=s^{3\Delta-2}A_b^{(0)}(E,T)$ at fixed
microscopic contact amplitudes and edge parameters. Once $\Delta$
is known, the amplitude ratio gives the exchange angle. In the range
$0<\Delta<1$ and $\delta_\pm\geq0$ considered here,
\begin{equation}
 \begin{aligned}
 r_0&\equiv\frac{A_2^{(0)}}{A_0^{(0)}}
          =\frac{\sin(\pi\delta_-)}{\sin(\pi\delta_+)},\\
 \tan\frac\theta2
      &=\frac{1-r_0}{1+r_0}\tan\frac{\pi\Delta}{2}.
 \end{aligned}
 \label{eq:V_unresolved_ratio}
\end{equation}
Together with $\delta_\pm=(\Delta\pm\theta/\pi)/2$, these relations
resolve the two directional correlation weights. For a quasiparticle
that does not excite the upstream mode, $\delta_-=0$, drain $2$ is
dark in this harmonic while drain $0$ is bright. For a nonchiral
quasiparticle both harmonics can be present. The question below is how
to use the amplitude relation when propagation is not entirely
unresolved.

\subsection{Measuring the propagation times and their leading effect}
\label{sec:three_pair_spectroscopy}
\label{sec:AB_flight_application}

First switch off tunneling at one QPC. The remaining pair realizes
the open spectrometer of Sec.~\ref{sec:device}, as listed in
Table~\ref{tab:three_pairs}. Exchange the source and remote detector
for each pair, keeping the other incoming voltages grounded and the
magnetic field fixed. The local currents constrain $\Delta$, while
the two remote curves constrain the directional weights and the
relative flight time through the fits of
Secs.~\ref{sec:directional_response} and \ref{sec:finite_flight}.
The three pairs probe the same local edge parameters on different
segments.

\begin{table}[tbp]
 \caption{Pair measurements in the three-contact device. Both remote
 source preparations are used for each row.}
 \label{tab:three_pairs}
 \begin{ruledtabular}
 \begin{tabular}{ccc}
 Active pair & Shared edge & QPC off\\
 $A,B$ & $C_1$ & $C$\\
 $B,C$ & $C_2$ & $A$\\
 $C,A$ & $C_0$ & $B$
 \end{tabular}
 \end{ruledtabular}
\end{table}

Let the two contacts on $C_a$ be separated by $D_a$, with $D_1=D$.
For uniform mode velocities, the measured relative delay is
\begin{equation}
 \begin{aligned}
 t_{*,a}&=t_{c,a}+t_{n,a}
         =D_a\left(\frac1{v_c}+\frac1{|v_n|}\right),\\
 \zeta_a&=\frac{Tt_{*,a}}{\hbar}.
 \end{aligned}
 \label{eq:V_segment_delays}
\end{equation}
The contact properties and incoming states must remain the same
when the unused contact is switched off and restored. These pair
measurements require that contact to be inactive: averaging over flux
with all three contacts active also retains other nonoscillating
current contributions.

Restore the third QPC and the central-source preparation.
For $\delta_\pm>0$ and $\Delta<1$, Appendix~\ref{app:AB_short_flight}
derives the leading changes
$\delta\mathcal I_b=\mathcal I_b-\mathcal I_b^{(0)}$:
\begin{equation}
 \begin{aligned}
 \delta\mathcal I_0
 &\simeq B_{\Delta,\theta}e^{\ii\theta/2}\tau_0^{3\Delta}
           \left(\frac T\hbar\right)^{3\Delta-2}
           f_\Delta(x)\zeta_2^{1-\Delta},\\
 \delta\mathcal I_2
 &\simeq B_{\Delta,\theta}e^{\ii\theta/2}\tau_0^{3\Delta}
           \left(\frac T\hbar\right)^{3\Delta-2}
           f_\Delta(x)\zeta_0^{1-\Delta},
 \end{aligned}
 \label{eq:V_AB_leading}
\end{equation}
with
\begin{equation}
 B_{\Delta,\theta}
 =-\frac{2\pi\Gamma(\Delta-1)}
          {\Gamma(\delta_+)\Gamma(\delta_-)}>0,
 \qquad x=\frac{qV}{T}.
 \label{eq:V_AB_fusion_coefficient}
\end{equation}
Here $f_\Delta$ is the local-current function in
Eq.~\eqref{eq:A_local_function}, and $\tau_0$ is the same vertex
normalization time used throughout. The factor multiplying
$f_\Delta\zeta_a^{1-\Delta}$ has units of time squared, as required
for $\mathcal I_b$. For a fixed device these expressions apply when
$Tt_{*,a}/\hbar\ll1$ and $|qV|t_{*,a}/\hbar\ll1$ on every segment,
within the weak-tunneling and edge-model regime already specified.
The fractional power means that a small $\zeta_a$ need not produce
a comparably small change in amplitude.

The local-current function and the crossed segment indices have a
simple origin. Two successive tunneling events at $B$ and $C$, with
time separation comparable to propagation along $C_2$, combine the
transfers $C_1\to C_2\to C_0$ into an effective transfer from the
source to drain $0$. The remaining correlation is the one that
produces $f_\Delta$. Events bordering $C_0$ similarly correct the
response in drain $2$. Events bordering the source segment $C_1$
would leave a transfer between equal-potential drains; their leading
local-current contribution vanishes. Thus only $t_{*,2}$ and
$t_{*,0}$ enter Eq.~\eqref{eq:V_AB_leading}. The source delay can
still enter higher terms in the flight-time expansion of the same
cubic current.

\subsection{Correcting the measured amplitudes}
\label{sec:AB_amplitude_correction}

The pairwise measurements can now be used to correct the AB data.
For the inferred parameters, evaluate the unresolved coefficients
in Eq.~\eqref{eq:V_unresolved_coefficients} and the leading terms in
Eq.~\eqref{eq:V_AB_leading}. The corresponding correction of each
measured amplitude is
\begin{equation}
 A_b^{\mathrm{corr}}=A_b^{\mathrm{meas}}
 \frac{|\mathcal I_b^{(0)}|}
      {|\mathcal I_b^{(0)}+\delta\mathcal I_b|},
 \qquad b=0,2.
 \label{eq:V_amplitude_correction}
\end{equation}
The common contact product and vertex normalization cancel from this
relative factor. No determination of the common loop phase is needed.
The modulus is taken after adding the two complex coefficients,
because a propagation correction changes both the magnitude and the
phase of a harmonic. The ratio
$A_2^{\mathrm{corr}}/A_0^{\mathrm{corr}}$ can then be compared with
the unresolved relation~\eqref{eq:V_unresolved_ratio}.

This procedure recovers the unresolved amplitudes to the accuracy
of the omitted propagation terms. Both the reference and the
leading-corrected harmonics must be nonzero and not anomalously
suppressed, since division by a small harmonic amplifies the omitted
remainder. The exactly dark chiral case is instead addressed by the
cancellation below. A useful correction need not be tiny, but its
neglected remainder must be small on the scale of the retained
harmonic.

The correction itself depends on $\theta$. If the nonoscillating
currents have already determined this angle, the corrected AB ratio
tests the same statistics through a different observable. If instead
the interferometer is to determine $\theta$, keep it as an unknown
and fit the measured ratio directly to
\begin{equation}
 \frac{A_2^{\mathrm{meas}}}{A_0^{\mathrm{meas}}}
 \simeq
 \frac{|\mathcal I_2^{(0)}(\theta)+\delta\mathcal I_2(\theta)|}
      {|\mathcal I_0^{(0)}(\theta)+\delta\mathcal I_0(\theta)|}.
 \label{eq:V_AB_ratio}
\end{equation}
The local and pairwise measurements constrain $\Delta$ and the delays
in this fit; correlations among their inferred parameters must be
retained. In either use, only the relative sums of mode times in
Eq.~\eqref{eq:V_segment_delays} are needed for the leading correction.
The full AB functions in Appendix~\ref{app:AB_full_kernel} also
depend on the separate charged and neutral times. A fit at arbitrary
flight time would require that additional information and is not
developed here.

\subsection{Chirality and the KFP doublet}
\label{sec:AB_robust_predictions}

The dark-harmonic prediction is stronger than the small-flight
expansion. If the selected quasiparticle does not excite the upstream
mode, $\delta_-=0$, its cubic AB harmonic in drain $2$ vanishes for
arbitrary ballistic flight times in the local model. After shifting
the integration times by their causal delays, the two QPC contributions
have the same propagation phase and cancel by exchange of those times
at equal drain potentials; Appendix~\ref{app:AB_dark} gives the explicit
cancellation. The bright harmonic in drain $0$ can
still depend on the loop flight time. The null concerns this cubic
flux harmonic, not the entire drain current.

The KFP doublet provides a useful application of the amplitude
correction without selecting one of its two components. With the
component-preserving transfers assumed in this section, charge and
neutral balance on every edge require the same species at all three
contacts of a cubic loop~\cite{Sukhorukov2026}. Both components in
Eq.~\eqref{eq:III_KFP_vertices} have
$\delta_+=1/6$, $\delta_-=1/2$, and $\theta=-\pi/3$. They therefore
have the same functions $\mathcal I_b$, including their flight-time
dependence. Their harmonics add with the common complex factor
$\Gamma_{\circlearrowright,+}+\Gamma_{\circlearrowright,-}$.
For a nonzero signal, this factor cancels from the amplitude ratio
and from Eq.~\eqref{eq:V_amplitude_correction}. The correction thus
applies to the whole doublet within the common-basis,
species-preserving model used here. Its unresolved ratio is $r_0=2$;
independence from the common mixture factor persists at finite flight
time, but the value $2$ itself does not.

For this doublet $B_{2/3,-\pi/3}\simeq2.58711$, and the leading
change scales as $\zeta_a^{1/3}$. To illustrate the correction,
consider $x=1$, equal segment lengths, $t_{c,a}=t_{n,a}$, and
$\zeta_a=0.01$. Numerical evaluation of the complete cubic integrals
in Appendix~\ref{app:AB_full_kernel} gives an amplitude ratio
$2.2716$, while the leading approximation gives $2.2845$.
Treating the complete calculated amplitudes as measured input to
Eq.~\eqref{eq:V_amplitude_correction} gives the corrected ratio
$1.9887$. Thus, in this example, a deviation of about $14\%$ from
the unresolved value is reduced to about $0.6\%$. This comparison
uses the known KFP weights and tests the leading propagation
approximation at the stated parameters; it neither extracts an
unknown angle independently nor models experimental noise.

The three pair measurements can also supply contact information that
the common cubic kernel does not separate, provided the common species
basis applies to all three pairs. Extend the strengths
$P_\alpha$ and scalar selectivities $\eta_\alpha$ of
Eqs.~\eqref{eq:III_total_strengths} and
\eqref{eq:III_component_selectivity} to $\alpha=C$.
The fitted mixture parameters obey
\begin{equation}
 \kappa_{AB}=\eta_A\eta_B,\qquad
 \kappa_{BC}=\eta_B\eta_C,\qquad
 \kappa_{CA}=\eta_C\eta_A.
 \label{eq:V_three_products}
\end{equation}
If all three products are nonzero,
\begin{equation}
 \eta_A^2=\frac{\kappa_{AB}\kappa_{CA}}{\kappa_{BC}},
 \qquad
 \frac{p_{\alpha,\pm}}{P_\alpha}=\frac{1\pm\eta_\alpha}{2},
 \label{eq:V_contact_reconstruction}
\end{equation}
with cyclic counterparts. The products fix the relative signs of
the selectivities, leaving a common interchange of the two species
labels. This determines the fractions at each contact in the
nondegenerate case; vanishing products can leave them undetermined.
The fractions and the common species basis must remain fixed between
preparations. Unchanged local KFP curves alone do not ensure this,
since the two components have identical local functions. For general
coherent transfers the three fitted parameters are pairwise overlaps,
not products of scalar selectivities, and
Eq.~\eqref{eq:V_contact_reconstruction} does not in general determine
individual component fractions.

These fractions do not determine the relative phase of the two loop
products, so DC measurements alone generally cannot predict the
absolute amplitude of the combined doublet signal. That missing phase does not
prevent measuring or correcting the AB amplitudes: their common
factor cancels in the relative correction above.

% RI-006, author-approved Conclusions with requested notation reminder, 16 December 2026.
\section{Conclusions}
\label{sec:conclusions}

The proposed two-contact spectrometer probes the directional
correlations of a tunneling excitation through stationary electrical
currents. A biased contact creates a disturbance on the common edge,
and an unbiased contact converts the arriving disturbance into a local
charge transfer. Reversing the source setting probes the two propagation
directions at fixed magnetic field. The leading signal is fourth order
in the tunneling amplitudes and requires neither a closed loop nor a
flux sweep. Its upstream component can reveal neutral correlations even
though no electrical charge travels upstream. Conversely, a vanishing
upstream current need not exclude neutral propagation when several
tunneling components contribute.

For one dominant quasiparticle species with known charge and temperature,
local tunneling constrains the scaling dimension, while the two remote
currents supply the additional information needed to resolve the
directional weights and exchange angle within the local Abelian model.
In the unresolved-flight limit, the difference and sum of the normalized
responses separate the sine and cosine dependence on that angle.
The large-bias laws provide an additional check of the scaling
dimension when the leading coefficient is nonzero. Their approach
can be slow, however, so the full voltage curves are preferable for
statistical inference, particularly when leading asymptotic terms
cancel.

The disorder-dominated edge at $\nu=2/3$ illustrates the information
available about a mixture. Its two charge-$e/3$ components have identical
local current--voltage dependences. The remote responses distinguish
pairs in which the same component tunnels at both contacts from pairs
involving opposite components. The same two response functions
suffice for coherent mixing of the doublet at the contacts in the
$SU(2)$-symmetric model. Fitting both directions determines the
overlap of the two contact polarizations on the shared edge, but
does not determine the individual polarizations or distinguish coherent
from incoherent mixing. When tunneling preserves the components in a
common basis, the overlap reduces to the product of the component
imbalances. Under this restriction, three pair measurements in a
three-contact device can determine the individual contact fractions
when all three products are nonzero, consistent with the model, and
the contact mixtures remain fixed. A common interchange of the
component labels remains undetermined.

Finite propagation can appreciably change these voltage curves and bias
the inferred parameters if it is omitted. The full fourth-order functions
allow the statistical angle or mixture parameter to be fitted together
with the relative charge--neutral time $t_c+t_n$, without imposing the
unresolved-flight approximation. The corresponding dimensionless delay is
$\zeta=T(t_c+t_n)/\hbar$, which compares this propagation time with the
thermal time $\hbar/T$. For a selected nonchiral excitation
with $0<\Delta<1$, the leading correction at fixed $qV/T$ is
proportional to $\zeta^{1-\Delta}$.
This fractional power explains why a small dimensionless delay can
produce a sizable change in the current. In a controlled small-correction
window, the ratio of the two leading correction coefficients supplies
another determination of the exchange angle. Both approaches require
weak contacts and a perturbative injection disturbance over the
detector's thermal correlation time. A sizable propagation effect within
the retained fourth-order response does not itself invalidate the
tunneling expansion. At large bias and fixed delay, the coefficients
of the leading asymptotic power are independent of the flight time
in the ideal ballistic model. This property need not extend to the
remaining current when a leading coefficient vanishes, or to the
full response at finite bias. Dispersion, attenuation, or
equilibration beyond the model may also change the asymptote.

For the KFP doublet the thermally resolved limit offers another
spectroscopic method. At fixed $qV/T$ and $\zeta\gg1$, the downstream
response becomes independent of the polarization overlap, and the
upstream response becomes proportional to it. The signed ratio gives
the overlap when this limit is reached, without absolute contact
calibration, provided the reference responses are nonzero and the
two readouts are relatively calibrated. This measures the same
parameter as the finite-flight fit.

Pair measurements on a three-path interferometer also supply the
parameters and relative delays needed for the leading propagation
corrections to its AB amplitudes, for a selected species or
component-preserving tunneling in a common doublet basis. Incorporating these corrections extends
the use of the earlier unresolved amplitude-ratio relation when the
omitted propagation terms remain small. A selected purely downstream
excitation retains its upstream-current null at finite ballistic
separation. At equal drain voltages, its dark cubic AB harmonic likewise
vanishes at arbitrary flight times within the local model. The
nonoscillating currents and interference amplitudes provide complementary
electrical probes of the same directional correlations.

% RI-006, Acknowledgments: author's requested adaptation, 16 December 2026.
\begin{acknowledgments}
During preparation of this work, OpenAI ChatGPT (GPT-6) was used to
assist with algebraic cross-checks, numerical verification, and
manuscript revision. 
\end{acknowledgments}

\appendix
% RI-006, Appendix A, reading draft v4, 13 December 2026.
\section{Local-current normalization and remote response functions}
\label{app:current_normalization}

This appendix fixes the normalization of the local current and gives the
operator-level integral definitions of the remote response functions.
For a selected species we abbreviate $q=q_{\ellv}$ and
$\Delta=\Delta_{\ellv}$ here. Appendix~\ref{app:unresolved_response} evaluates their unresolved-flight
limit; finite propagation enters the subsequent analysis of flight times.

\subsection{Current through one contact}
\label{app:local_current}

A transfer at one QPC contains one vertex on each of two independent
edges. At fixed QPC positions, their two-point functions multiply to
\begin{equation}
 \big\langle\cA_\alpha(t)\cA_\alpha^\dagger(0)\big\rangle_0
   =g_{2\Delta}^{>}(t),
 \label{eq:A_local_correlator}
\end{equation}
where $g_\beta^>$ is defined in
Eq.~\eqref{eq:II_thermal_correlator}. The exponent is $2\Delta$, because
each edge contributes $\Delta$. Its Fourier transform, with the positive
time regulator retained until the transform is formed, is
\begin{align}
 \mathcal P_\Delta(E,T)
 &=\int_{-\infty}^{\infty}\dd t\,e^{\ii Et/\hbar}
                              g_{2\Delta}^{>}(t)\nonumber\\
 &=\frac{\tau_0^{2\Delta}}{\Gamma(2\Delta)}
   \left(\frac{2\pi T}{\hbar}\right)^{2\Delta-1}
   e^{E/(2T)}\nonumber\\
 &\quad\times\left|\Gamma\!\left(\Delta+\frac{\ii E}{2\pi T}\right)\right|^2.
 \label{eq:A_local_spectrum}
\end{align}
This is a low-energy scaling expression within the validity regime of
the edge theory. The spectrum has units of time and obeys detailed
balance,
$\mathcal P_\Delta(-E,T)=e^{-E/T}\mathcal P_\Delta(E,T)$.

The forward and reverse rates at contact $\alpha$ are
$|\Gamma_\alpha|^2\mathcal P_\Delta(\pm\epsilon_\alpha,T)/\hbar^2$.
Their difference gives the directed current,
\begin{equation}
 j_\alpha^{(2)}=\frac{q|\Gamma_\alpha|^2}{\hbar^2}
 \big[\mathcal P_\Delta(\epsilon_\alpha,T)
      -\mathcal P_\Delta(-\epsilon_\alpha,T)\big].
 \label{eq:A_local_current}
\end{equation}
Factoring out the strength in Eq.~\eqref{eq:II_contact_strengths}
yields Eq.~\eqref{eq:II_local_current}, with
\begin{equation}
 f_\Delta(y)=\frac{2(2\pi)^{2\Delta-1}}{\Gamma(2\Delta)}
 \sinh\!\left(\frac y2\right)
 \left|\Gamma\!\left(\Delta+\frac{\ii y}{2\pi}\right)\right|^2.
 \label{eq:A_local_function}
\end{equation}
Thus $f_\Delta(-y)=-f_\Delta(y)$ and $f_\Delta(0)=0$; positive released
energy gives a positive directed current. The regulated electron
reference gives $f_1(y)=2\pi y$. In this normalization $p_\alpha$ is a
contact strength; the leading electron transmission probability is
$4\pi^2p_\alpha$.

\subsection{Definition of the remote response functions}
\label{app:response_definition}

The remote current requires both contacts. To define its dimensionless
response for a selected species, form the complete nested average in
Eq.~\eqref{eq:II_quartic_current}, then retain the term proportional to
$|\Gamma_A|^2|\Gamma_B|^2$. Denote this full mixed term by
\begin{equation}
 \begin{aligned}
 \mathcal M_r(t_1,t_2,t_3;V,D)
  ={}&\Big[\Big\langle
       [[[\widehat I_b(0),H_T(t_1)],H_T(t_2)],\\
     &\hspace{5.3em}H_T(t_3)]
       \Big\rangle_0\Big]_{AB},
 \end{aligned}
 \label{eq:A_mixed_average}
\end{equation}
Here $V$ is the applied source voltage. For $r=\dd$, take $b=2$ and
$(V_0,V_1,V_2)=(V,0,0)$; for $r=\uu$, take $b=0$ and
$(V_0,V_1,V_2)=(0,0,V)$. The subscript $AB$ selects the complete mixed
term after current assembly. The time and distance dependence is
determined by the vertex correlations in
Eq.~\eqref{eq:II_spatial_correlator}.
The exact defining integrals are
\begin{equation}
 \begin{aligned}
 R_r(x,\zeta)={}&\frac{\ii}{qT\hbar^2p_Ap_B}
 \int_{-\infty}^{0}\dd t_1
 \int_{-\infty}^{t_1}\dd t_2
 \int_{-\infty}^{t_2}\dd t_3\\
 &\times\mathcal M_r(t_1,t_2,t_3;V,D).
 \end{aligned}
 \label{eq:A_remote_integral}
\end{equation}
Rescaling the three times by $\hbar/T$ makes the integral dimensionless.
In the completed stationary two-mode response, propagation enters through
the relative delay $t_*=t_c+t_n$, hence $\zeta=Tt_*/\hbar$, together
with the bias variable $x=qV/T$. The current
operator already includes the incidence signs, in particular
$\widehat I_0=-\widehat j_A$. No additional sign is attached to the
upstream preparation.

All current contributions and time-ordering sectors of the normalized
expansion are retained in Eq.~\eqref{eq:A_mixed_average}. Three nested
commutators of Hermitian operators give an anti-Hermitian operator, so
the factor $\ii$ in Eq.~\eqref{eq:A_remote_integral} makes $R_r$ real.
These are signed current response functions. Their definition includes
virtual and local short-time terms together with the propagating terms.
For the KFP doublet the same construction is applied before contracting
the component indices. Appendix~\ref{app:KFP_components} gives the two
response functions and the weighting for general coherent transfers
within this doublet.

% RI-006, Appendix B for Section III, reading draft v3, 14 December 2026.
% Existing complete remote kernel with its selected-species decomposition.
\section{Remote response in the unresolved-flight limit}
\label{app:unresolved_response}

This appendix evaluates the remote response defined in
Appendix~\ref{app:response_definition} when the propagation times are
unresolved on the voltage and thermal scales. The contacts remain
distinct, with $A$ upstream of $B$; the limit is taken after assembling
the complete current. We keep the local QPC dimension $\Delta$
separate from the products of mode coefficients at the two contacts.
For a selected quasiparticle these products are $c=\delta_+$ and
$n=\delta_-$, so $c+n=\Delta$. For the two KFP components,
$(c,n)=(1/6,1/2)$ or $(1/6,-1/2)$, whereas the local dimension is
$\Delta=2/3$ in both cases.

\subsection{Thermal integrals and current coefficients}

The fourth-order term contains a tunneling event and its conjugate at
each QPC. Their contractions on the outer edges fix the local powers,
while contractions connecting the two contacts on $C_1$ contain the
mutual product $\beta=c+n$. Depending on the relative orientations of the two tunneling pairs,
the cross-correlation powers enter as $+\beta$ or $-\beta$.

Before removing the positive time regulator, the complete current also
contains two identity terms from coincident injector events. At either
collision, the opposite injector voltage phases cancel. The remaining
detector pair is proportional to
$\sin(\epsilon_{\mathrm{det}}\tau/\hbar)$, where $\tau$ is its time
separation. Both identity terms, including their finite distributional
contributions, therefore vanish at the unbiased detector. This
cancellation follows from the assembled current and holds for both KFP
component pairs.

After summing the remaining operator orderings, introduce positive
dimensionless time gaps $u,v,w$, measured in units $\hbar/(\pi T)$,
and write $S_t=\sinh t$. The required integrals are
\begin{align}
 D_\sigma^{(\beta)}(x)
 &=\int_0^\infty\dd u\,\dd v\,\dd w\,
 \frac{\sin[x(v+w)/\pi]}
 {(S_{u+v}S_{v+w})^{2\Delta}}\nonumber\\
 &\quad\times
 \left(\frac{S_{u+v+w}S_v}{S_uS_w}\right)^{\sigma\beta},
 \label{eq:B_D_integral}\\
 N_\sigma^{(\beta)}(x)
 &=\int_0^\infty\dd u\,\dd v\,\dd w\,
 \frac{\sin(xv/\pi)}
 {(S_{u+v+w}S_v)^{2\Delta}}\nonumber\\
 &\quad\times
 \left(\frac{S_{u+v}S_{v+w}}{S_uS_w}\right)^{\sigma\beta},
 \label{eq:B_N_integral}
\end{align}
with $\sigma=\pm1$. Their dependence on the fixed local exponent
$\Delta$ is implicit. The thermal factors are positive; the voltage
sines and exchange factors determine the signs of the current.
In particular, the sine in Eq.~\eqref{eq:B_N_integral} cancels one
power at $v=0$, leaving $v^{1-2\Delta}$. The integrals converge for
the selected-vertex range $0<\Delta<1$ and for both KFP component
pairs. The regulated free-electron endpoint is a separate reference.

The sum of the ordered exchange factors gives
\begin{align}
 R_{\dd}(x,0)
 ={}&16\pi^{4\Delta-3}\sin(\pi\Delta)\sin(\pi c)
 \sum_{\sigma=\pm1}\Big\{\nonumber\\
 &\sin[\pi(\Delta-\sigma n)]D_\sigma^{(\beta)}(x)
 \nonumber\\
 &+\sin[\pi(\Delta-\sigma c)]N_\sigma^{(\beta)}(x)
 \Big\}.
 \label{eq:B_remote_kernel}
\end{align}
The prefactor $\pi^{4\Delta-3}$ follows from the eight quasiparticle vertices
and three time integrations in the normalization
$(qT/\hbar)p_Ap_B$. The upstream response is obtained by interchanging
$c$ and $n$ in Eq.~\eqref{eq:B_remote_kernel}; $\beta$ and $\Delta$
are unchanged. To see the current sign, the reversed preparation has
$(\epsilon_A,\epsilon_B)=(0,-qV)$ and measures $I_0=-j_A$.
Reflection exchanges the mode products, and bias oddness cancels this
minus sign. No extra sign multiplies the reflected expression.

Equations~\eqref{eq:B_D_integral}--\eqref{eq:B_remote_kernel} are odd
in $x$ and vanish at equilibrium. The conductance follows by replacing
the voltage sines with $(v+w)\cos[x(v+w)/\pi]/\pi$ and
$v\cos(xv/\pi)/\pi$, respectively. These are signed current response
functions, rather than positive transition rates.

\subsection{Directional weights of a selected quasiparticle}
\label{app:selected_decomposition}

For one selected vertex, $\beta=\Delta$. Setting $c=\Delta$ and
$n=0$ defines the chiral reference,
\begin{align}
 R_\Delta^{\mathrm{ch}}(x)
 ={}&16\pi^{4\Delta-3}\sin^2(\pi\Delta)\Big\{
 \nonumber\\
 &\sin(\pi\Delta)
 [D_+^{(\Delta)}(x)+D_-^{(\Delta)}(x)]\nonumber\\
 &+\sin(2\pi\Delta)N_-^{(\Delta)}(x)\Big\}.
 \label{eq:B_chiral_reference}
\end{align}
The corresponding upstream current is zero. Because $\beta=\Delta$,
all four thermal integrals now depend on $\Delta$ and $x$, but not
separately on $c$ and $n$. The directional weights enter only through
their exchange coefficients.

Multiplying the chiral reference by
$\sin^2(\pi c)/\sin^2(\pi\Delta)$ reproduces the $D_+$ term in
Eq.~\eqref{eq:B_remote_kernel}. After subtracting this contribution
and using $c+n=\Delta$, the remaining coefficients of
$D_-$, $N_+$, and $N_-$ are proportional to
$2\cos(\pi\Delta)$, $1$, and $1$, with common factor
$16\pi^{4\Delta-3}\sin(\pi\Delta)\sin(\pi c)\sin(\pi n)$.
Define the resulting second voltage function,
\begin{align}
 W_\Delta(x)
 ={}&16\pi^{4\Delta-3}\sin(\pi\Delta)\Big\{
 \nonumber\\
 &2\cos(\pi\Delta)D_-^{(\Delta)}(x)
 +N_+^{(\Delta)}(x)+N_-^{(\Delta)}(x)\Big\}.
 \label{eq:B_common_waveform}
\end{align}
The two responses therefore take the form
\begin{align}
 R_{\dd}(x,0)
 ={}&\frac{\sin^2(\pi\delta_+)}{\sin^2(\pi\Delta)}
 R_\Delta^{\mathrm{ch}}(x)\nonumber\\
 &+\sin(\pi\delta_+)\sin(\pi\delta_-)\,W_\Delta(x),
 \label{eq:B_selected_down}\\
 R_{\uu}(x,0)
 ={}&\frac{\sin^2(\pi\delta_-)}{\sin^2(\pi\Delta)}
 R_\Delta^{\mathrm{ch}}(x)\nonumber\\
 &+\sin(\pi\delta_+)\sin(\pi\delta_-)\,W_\Delta(x).
 \label{eq:B_selected_up}
\end{align}
Both functions on the right are fixed once $\Delta$ is known. The
common $W_\Delta$ term cancels in their difference, and
$\sin^2(\pi\delta_+)-\sin^2(\pi\delta_-)
=\sin(\pi\Delta)\sin\theta$ gives
Eq.~\eqref{eq:III_selected_difference}. Their sum retains the common
term. The identities
\begin{align*}
 \sin^2(\pi\delta_+)+\sin^2(\pi\delta_-)
 &=1-\cos(\pi\Delta)\cos\theta,\\
 2\sin(\pi\delta_+)\sin(\pi\delta_-)
 &=\cos\theta-\cos(\pi\Delta)
\end{align*}
give Eq.~\eqref{eq:III_selected_sum}, which supplies the cosine
dependence used together with the difference in the main text.

\paragraph*{Large-bias limit.}
For $x=qV/T\gg1$, the injector can resolve time intervals much
shorter than the detector thermal time. In the $N_\sigma$ terms,
the voltage phase depends only on $v$, so their leading contribution
comes from $v\sim\pi/x$ while $u,w$ remain of thermal order.
The cross-correlation ratio in Eq.~\eqref{eq:B_N_integral} then
tends to one for both signs of $\sigma$. The remaining integral is
the positive thermal moment
\begin{equation}
 K_\Delta=\int_0^\infty\frac{s\,\dd s}{(\sinh s)^{2\Delta}}
 =\frac{2^{2\Delta-3}\pi\Gamma(\Delta)^2}
 {\Gamma(2\Delta)\sin(\pi\Delta)}.
 \label{eq:B_high_bias_moment}
\end{equation}
It is finite for $0<\Delta<1$. Using the sine transform of
$v^{-2\Delta}$ gives the common leading term
\begin{equation}
 N_\sigma^{(\Delta)}(x)
 =\frac{\pi K_\Delta}
 {2\Gamma(2\Delta)\sin(\pi\Delta)}
 \left(\frac{x}{\pi}\right)^{2\Delta-1}
 +o(x^{2\Delta-1}).
 \label{eq:B_high_bias_N}
\end{equation}
In contrast, the phase in $D_\sigma$ depends on $v+w$, making both
intervals short. These terms are of order $x^{2\Delta-2}$ for
$\Delta<1/2$, of order $\log x/x$ at $\Delta=1/2$, and of order
$x^{4\Delta-3}$ for $\Delta>1/2$. In the last case the remaining
interval $u$ is also short. All three orders are smaller than the
term in Eq.~\eqref{eq:B_high_bias_N} at fixed $0<\Delta<1$.

Define the real positive coefficient
\begin{equation}
 a_\Delta=\frac{(2\pi)^{2\Delta}\Gamma(\Delta)^2}
 {\Gamma(2\Delta)^2}.
 \label{eq:B_high_bias_coefficient}
\end{equation}
Substitution into Eqs.~\eqref{eq:B_chiral_reference} and
\eqref{eq:B_common_waveform} gives
\begin{equation}
 \begin{aligned}
 R_\Delta^{\mathrm{ch}}(x)
 &=a_\Delta\sin(2\pi\Delta)x^{2\Delta-1}
   +o(x^{2\Delta-1}),\\
 W_\Delta(x)
 &=\frac{2a_\Delta}{\sin(\pi\Delta)}x^{2\Delta-1}
   +o(x^{2\Delta-1}).
 \end{aligned}
 \label{eq:B_high_bias_references}
\end{equation}
The exchange factors in Eq.~\eqref{eq:B_remote_kernel} sum to
$\sin(2\pi c)$ for the downstream current and to $\sin(2\pi n)$
for the upstream current, with the common normalization
$a_\Delta$. This yields Eq.~\eqref{eq:III_high_bias_currents}.
The results at negative $x$ follow by oddness. The surviving thermal
moment explains why the voltage power is $2\Delta-1$, rather than
the power $4\Delta-3$ obtained by making all three intervals short.

A zero of a displayed sine coefficient cancels that order, not
necessarily the complete response. At $\Delta=1/2$, for example,
$W_{1/2}(x)\to4\pi^2$, whereas the $N_\sigma$ contribution to
$R_{1/2}^{\mathrm{ch}}$ cancels exactly. Setting $r=v+w$ in
$D_+^{(1/2)}+D_-^{(1/2)}$, the remaining two positive integrals
produce the small-$r$ envelope $\pi\log(8/r)+o(1)$.
Its sine transform, with the normalization $16/\pi$ in
Eq.~\eqref{eq:B_chiral_reference}, gives
\begin{equation}
 R_{1/2}^{\mathrm{ch}}(x)
 =\frac{16\pi}{x}
 \left[\log\!\left(\frac{8x}{\pi}\right)+\gamma_E\right]
 +o(x^{-1}),
 \label{eq:B_half_chiral_asymptote}
\end{equation}
where $\gamma_E$ is Euler's constant. The large-bias expansions are
taken at fixed $\Delta$ in the fractional range. They are not
uniform near a canceled leading coefficient or at the free-electron
endpoint. At finite bias, their accuracy must be checked against
the complete functions; the leading powers alone do not specify an
accuracy threshold.

\subsection{The KFP doublet}
\label{app:KFP_components}

For the KFP doublet, $\beta=2/3$ for the same-component pair and
$\beta=-1/3$ for the opposite pair. The local exponent remains
$\Delta=2/3$ in all four responses. Substituting $c=1/6$ and
$n=\pm1/2$ in Eq.~\eqref{eq:B_remote_kernel}, and interchanging
$c,n$ for the upstream current, gives
\begin{align}
 R_{\dd}^{\mathrm s}(x,0)
 ={}&2\sqrt3\,\pi^{-1/3}\Big[
 D_+^{(2/3)}-D_-^{(2/3)}\nonumber\\
 &\qquad+2N_+^{(2/3)}+N_-^{(2/3)}\Big],
 \label{eq:B_KFP_same_down}\\
 R_{\uu}^{\mathrm s}(x,0)
 ={}&2\sqrt3\,\pi^{-1/3}\Big[
 4D_+^{(2/3)}+2D_-^{(2/3)}\nonumber\\
 &\qquad+2N_+^{(2/3)}-2N_-^{(2/3)}\Big],
 \label{eq:B_KFP_same_up}\\
 R_{\dd}^{\mathrm o}(x,0)
 ={}&2\sqrt3\,\pi^{-1/3}\Big[
 -D_+^{(-1/3)}+D_-^{(-1/3)}\nonumber\\
 &\qquad+2N_+^{(-1/3)}+N_-^{(-1/3)}\Big],
 \label{eq:B_KFP_opposite_down}\\
 R_{\uu}^{\mathrm o}(x,0)
 ={}&2\sqrt3\,\pi^{-1/3}\Big[
 -4D_+^{(-1/3)}-2D_-^{(-1/3)}\nonumber\\
 &\qquad+2N_+^{(-1/3)}-2N_-^{(-1/3)}\Big].
 \label{eq:B_KFP_opposite_up}
\end{align}
Here $D_\pm^{(\beta)}$ and $N_\pm^{(\beta)}$ are the functions of
$x$ defined in Eqs.~\eqref{eq:B_D_integral} and
\eqref{eq:B_N_integral}; their argument is suppressed on the right.
Their superscript denotes the mutual product $\beta$, not the local
scaling dimension. The opposite-component pair changes both the
exchange coefficients and these thermal integrals. Since
$\beta\ne\Delta$ for that pair, the selected-vertex decomposition
in Eqs.~\eqref{eq:B_selected_down} and \eqref{eq:B_selected_up}
does not apply to it.

The leading $N_\sigma$ contribution just derived is independent of
the mutual product $\beta$: the cross-correlation ratio tends to
one for both KFP pairs as well. Hence, for $x\to+\infty$,
\begin{equation}
 \begin{aligned}
 R_{\dd}^{\mathrm s}(x,0),\ R_{\dd}^{\mathrm o}(x,0)
 &=\frac{\sqrt3}{2}a_{2/3}x^{1/3}+o(x^{1/3}),\\
 R_{\uu}^{\mathrm s}(x,0),\ R_{\uu}^{\mathrm o}(x,0)
 &=o(x^{1/3}).
 \end{aligned}
 \label{eq:B_high_bias_KFP}
\end{equation}
The leading upstream term cancels, but the upstream currents are
not identically zero. Since the downstream coefficient is the same
for both pairs, this leading limit also loses the mixture dependence.
Determining $\kappa$ requires the terms that distinguish the pair
sectors, retained in the complete finite-bias functions above.

Table~\ref{tab:KFP_component_responses} gives sample values. The two
component pairs have the same local exponent but opposite upstream signs.

\begin{table}[tbp]
 \caption{Component-resolved KFP responses at $x=qV/T=1$ and
 $\zeta=0$. The charge-mode product is $1/6$ and the local exponent
 is $\Delta=2/3$ in both rows. The dimensionless currents have the
 normalization of Eq.~\eqref{eq:II_remote_functions}; the numerical
 values are rounded.}
 \label{tab:KFP_component_responses}
 \begin{ruledtabular}
 \begin{tabular}{l c r r}
 Pair & Neutral product & $R_{\dd}$ & $R_{\uu}$ \\
 \hline
 Same & $1/2$ & $36.100$ & $96.361$ \\
 Opposite & $-1/2$ & $6.246$ & $-23.054$
 \end{tabular}
 \end{ruledtabular}
\end{table}

\paragraph*{General doublet transfers.}
The reduction to two response functions is a consequence of the
$SU(2)$ symmetry of the KFP neutral sector. Consider the general
tunneling matrices introduced in Sec.~\ref{sec:KFP_components}.
On the external edges $C_0$ and $C_2$, the two-point functions are
diagonal in the component index and have the same scalar form for
both components. Contracting these indices in the mixed
fourth-order current leaves $\bm\Gamma_A\bm\Gamma_A^\dagger$ and
$\bm\Gamma_B^\dagger\bm\Gamma_B$ acting on the common edge $C_1$.
Factoring out $P_AP_B$ gives the normalized matrices of
Eq.~\eqref{eq:III_coherent_matrices}.

Let $K_{ii'jj'}$ be the response tensor with the component indices of
$\cV_{i,1}^\dagger$ and $\cV_{i',1}$ at $A$, and of $\cV_{j',1}$
and $\cV_{j,1}^\dagger$ at $B$. Here the operator orderings and
time integrations are those of the fourth-order current; the common
factor $(qT/\hbar)P_AP_B$ has been removed. The two charge-$e/3$
vertices form a spinor of the $SU(2)_1$ neutral theory. Their
four-point function at any ordering and time admits two independent
invariant tensors. The charge factors, exchange of entire transfers,
and time integrations do not change this tensor structure, so
\begin{equation}
 K_{ii'jj'}=K_1\delta_{ii'}\delta_{jj'}
              +K_2\delta_{ij'}\delta_{i'j}.
 \label{eq:B_KFP_invariant_tensor}
\end{equation}
The functions $K_1,K_2$ depend on the preparation, voltage and flight
time, with the direction index suppressed. Taking $i=i'$ and $j=j'$
identifies $K_1=R_r^{\mathrm o}$ when $i\ne j$ and
$K_1+K_2=R_r^{\mathrm s}$ when $i=j$. Consequently the normalized
response for arbitrary coherent transfers is
\begin{equation}
 \begin{aligned}
 \sum_{ii'jj'}(\rho_A)_{ii'}(\rho_B)_{jj'}K_{ii'jj'}
 &=K_1+K_2\operatorname{Tr}(\rho_A\rho_B)\\
 &=\frac{1+\kappa}{2}R_r^{\mathrm s}
   +\frac{1-\kappa}{2}R_r^{\mathrm o},
 \end{aligned}
 \label{eq:B_KFP_matrix_weights}
\end{equation}
with $\kappa$ given by Eq.~\eqref{eq:III_coherent_kappa}.
This argument is independent of the propagation times; it applies
when the neutral propagation is described by the $SU(2)_1$ theory
and the contact matrices are expressed in the common basis.
Without this symmetry the off-diagonal contractions need not be
related to the two diagonal pair responses.

\subsection{Free-electron reference}
\label{app:remote_free_reference}

For a free downstream electron channel, the leading transmission
probability of contact $\alpha$ is $4\pi^2p_\alpha$ in our
normalization; see Appendix~\ref{app:local_current}. With the outer
source biased and the other reservoirs grounded, a carrier reaches
the remote drain after transmission through both contacts. Source
reversal cannot send it upstream. Thus
\begin{equation}
 \begin{aligned}
 I_{2\leftarrow0}^{(4)}
 &=\frac{e^2}{h}(4\pi^2p_A)(4\pi^2p_B)V,\\
 I_{0\leftarrow2}^{(4)}&=0.
 \end{aligned}
 \label{eq:III_free_reference}
\end{equation}
In the normalization of Eq.~\eqref{eq:II_remote_functions}, this
gives $R_{\dd}^{\mathrm{free}}(x)=8\pi^3x$ and
$R_{\uu}^{\mathrm{free}}(x)=0$.
This scattering calculation treats $\Delta=1$ directly and does not
require extrapolating the fractional integrals to their endpoint.

% RI-006, Appendix C for Sections II--IV, reading draft v3.
% Complete finite-flight kernel, short-flight coefficient, and high-bias limits.
\section{Remote response at finite flight time}
\label{app:finite_flight}

This appendix evaluates the remote current defined in
Appendix~\ref{app:response_definition} with the propagation delays
retained. We use the local two-mode model and the products $c,n$
introduced in Appendix~\ref{app:unresolved_response}. For one selected
quasiparticle, $c=\delta_+$, $n=\delta_-$ and $c+n=\Delta<1$.
For the KFP doublet, the pairs are $(c,n)=(1/6,\pm1/2)$ and the
local exponent remains $\Delta=2/3$. A negative mutual product does
not change this local exponent.

\subsection{Complete finite-flight integral}
\label{app:finite_kernel}

The fourth-order average contains a tunneling operator and its
conjugate at each contact. When the two injector events approach the
same time, the leading product of their operators is a number times
the identity operator, leaving only the detector pair. The complete
current contains two contributions of this kind. Their concentration
at coincident times does not by itself make their time integrals
zero, so they must be retained until their coefficients have been
combined with the positive time regulator still present.
At coincidence the opposite injector voltage phases cancel.
The remaining detector pair is proportional to
$\sin(\epsilon_{\mathrm{det}}\tau/\hbar)$, where $\tau$ is its time
separation; see Appendix~\ref{app:unresolved_response}.
Since the detector is unbiased, $\epsilon_{\mathrm{det}}=0$ and
both coefficients vanish. There is therefore no residual contribution
from these coincident-time integrals when the regulator is removed.

In the complete stationary integral, a common shift of the two
propagation fronts can be absorbed in the integration variables.
The voltage factors and total exchange factor are unchanged while
the causal ordering of the contacts is preserved. The response thus
depends on $t_*=t_c+t_n$. We evaluate it in the representation
$t_c\to0^+$, $t_n\to t_*$ at fixed $t_*$, after summing the current
contributions. The remaining integration region that shrinks with
$t_c$ gives zero in the stated exponent range. The physical contacts
remain distinct.

The four chronologically ordered tunneling events define three
successive positive time intervals. Denote these intervals, in units
$\hbar/(\pi T)$, by $u,v,w$, and write $L=\pi\zeta$ and
$S_t=\sinh t$. Correlations between events at different contacts
contain the two propagation delays. Their magnitudes for the two
orientations are
\begin{equation}
 \begin{aligned}
 g_-(t)&=|S_t|^{-c}|S_{t+L}|^{-n},\\
 g_+(t)&=|S_t|^{-c}|S_{t-L}|^{-n}.
 \end{aligned}
 \label{eq:C_front_envelopes}
\end{equation}
They contain the magnitudes of the thermal factors; their exchange
phases are kept explicitly below. For $\sigma=\pm1$, define
\begin{align}
 \mathcal D_\sigma
 &=\frac{1}{(S_{u+v}S_{v+w})^{2\Delta}}
 \left[\frac{g_-(u)g_-(w)}
 {g_-(u+v+w)g_+(v)}\right]^\sigma,
 \nonumber\\
 \mathcal N_\sigma
 &=\frac{1}{(S_vS_{u+v+w})^{2\Delta}}
 \left[\frac{g_-(u)g_+(w)}
 {g_-(u+v)g_+(v+w)}\right]^\sigma.
 \label{eq:C_current_envelopes}
\end{align}
Their arguments $u,v,w,L$ are suppressed. Summing the operator
orderings and pairing the two transfer orientations gives
\begin{align}
 R_{c,n}(x,\zeta)
 ={}&16\pi^{4\Delta-3}\sin(\pi c)
 \nonumber\\
 &\times\int_0^\infty\dd u\,\dd v\,\dd w
 \sum_{\sigma=\pm1}\Big\{
 \nonumber\\
 &\sin(\pi\Delta)
 \sin\!\bigl\{\pi[\Delta-\sigma n\Theta(v-L)]\bigr\}
 \nonumber\\
 &\qquad\times\mathcal D_\sigma\sin[x(v+w)/\pi]
 \nonumber\\
 &+\sin[\pi(\Delta-\sigma c)]
 \mathcal N_\sigma\sin(xv/\pi)
 \nonumber\\
 &\qquad\times
 \sin\!\Bigl(\pi\bigl[\Delta+\sigma n
 \{\Theta(w-L)
 \nonumber\\
 &\hspace{9em}-\Theta(v+w-L)\}\bigr]\Bigr)
 \Big\}.
 \label{eq:C_full_kernel}
\end{align}
Here $\Theta$ is the Heaviside function. Its changes retain the
exchange phases when a propagation front is crossed. The local
exponent $\Delta$ in this expression is held fixed when the mutual
products are interchanged.

The two measured directions are
\begin{equation}
 R_{\dd}(x,\zeta)=R_{c,n}(x,\zeta),\qquad
 R_{\uu}(x,\zeta)=R_{n,c}(x,\zeta).
 \label{eq:C_directional_mapping}
\end{equation}
In the reversed preparation, $I_0=-j_A$ and the injector energy is
$-qV$. Bias oddness cancels this incidence minus sign, so no additional
sign multiplies the second relation. At $L=0$, the step functions
and envelopes reduce Eq.~\eqref{eq:C_full_kernel} to
Eq.~\eqref{eq:B_remote_kernel}. For $n=0$, $L$ drops out of
$R_{c,0}$ and $R_{0,c}=0$: a quasiparticle that does not excite
the upstream mode cannot produce a current at the upstream detector,
even at finite contact separation.

The functions are real and odd in $x$, and vanish at $x=0$.
Their voltage derivatives follow by differentiating the two explicit
sines at fixed $L,c,n,\Delta$. The correlation factors have
power-law singularities when a time difference equals a propagation
delay. Their neighborhoods give finite contributions and must be
included in the integrations over the time intervals $u,v,w$.
Equation~\eqref{eq:C_full_kernel} retains the full dependence on
$\zeta$, without a small-flight-time approximation. It is still a
fourth-order result subject to the weak-tunneling and edge-model
conditions of Sec.~\ref{sec:validity}.

\subsection{Large bias at finite flight time}
\label{app:finite_high_bias}

The leading large-bias term of Eq.~\eqref{eq:C_full_kernel} can
be obtained without expanding in $L$. As in
Appendix~\ref{app:unresolved_response}, put $k=x/\pi$ and consider
the terms with the voltage factor $\sin(kv)$. At large positive
$x$, their most singular dependence on $v$ gives the leading
sine transform. For small $v$ and thermal $u,w$,
\begin{equation}
 \mathcal N_\sigma\simeq v^{-2\Delta} S_{u+w}^{-2\Delta}.
 \label{eq:C_full_high_bias_N}
\end{equation}
All shifted correlation factors in the ratio in
Eq.~\eqref{eq:C_current_envelopes} cancel in this limit:
the two injector events are too close in time to distinguish
their propagation shifts. Similarly, the phase multiplying
$\mathcal N_\sigma$ reduces to $\sin(\pi\Delta)$, except when $w$
lies in the interval $L-v<w<L$. The width of this interval is $v$,
and its correlation factors are locally integrable for $|n|<1$.
For thermal $u,w$ its integrated contribution is subleading.

The remaining $u,w$ integral is the same thermal moment
$K_\Delta$ in Eq.~\eqref{eq:B_high_bias_moment}, irrespective of
the flight time. Its sine transform is
\begin{equation*}
 \int_0^\infty\dd v\,v^{-2\Delta}\sin(kv)
 =\Gamma(1-2\Delta)\cos(\pi\Delta)\,k^{2\Delta-1},
\end{equation*}
with the product of the gamma and cosine factors taken by
continuity at $\Delta=1/2$. Summing the remaining exchange
factors gives
$\sum_\sigma\sin[\pi(\Delta-\sigma c)]
 =2\sin(\pi\Delta)\cos(\pi c)$.

The terms oscillating with $v+w$ require two short intervals
instead of one to obtain their short-time contribution. This
additional integration reduces the power of $x$. Contributions
where all intervals are short give at most the power
$x^{4\Delta-3}$, which is subleading for $0<\Delta<1$. Endpoints
with one more short interval can also produce logarithms in
subleading terms. At fixed $L>0$, the additional singularities
at the separated propagation fronts have integrable powers
$|c|,|n|\leq\Delta$; their sine transforms are weaker than that
of $v^{-2\Delta}$. If $L$ goes to zero on the scale $1/k$, the
fronts near the origin must be integrated together with the
short intervals, giving subleading contributions from that
region. Thus for the physical pairs considered here,
\begin{equation}
 R_{c,n}(x,\zeta)
 =a_\Delta\sin(2\pi c)x^{2\Delta-1}
    +o(x^{2\Delta-1}),
 \label{eq:C_full_high_bias}
\end{equation}
where $a_\Delta$ is given in Eq.~\eqref{eq:B_high_bias_coefficient}.
The result holds for fixed $\zeta\geq0$ and for the limit
$x\to\infty$, $\zeta\to0$ with $x\zeta$ fixed. It does not assert
a uniform remainder over all delays or that a nonzero leading
coefficient is reached accurately at moderate bias. In particular,
if $c=\pm1/2$ the leading coefficient vanishes, and the remaining
current can depend on $\zeta$. Negative bias follows from oddness.

\subsection{Resolved-flight limit}
\label{app:resolved_flight}

Consider now fixed $x$ and $L\to\infty$. In the region of finite
$u,v,w$, the shifted thermal factors of the opposite mode in the
ratios in Eq.~\eqref{eq:C_current_envelopes} reduce to
\begin{align*}
 &\left[\frac{S_{u+v+w+L}S_{L-v}}
               {S_{u+L}S_{w+L}}\right]^{\sigma n}\to1,\\
 &\left[\frac{S_{u+v+L}S_{L-v-w}}
               {S_{u+L}S_{L-w}}\right]^{\sigma n}\to1.
\end{align*}
In each ratio the leading exponential factors cancel. The shifted
step functions in Eq.~\eqref{eq:C_full_kernel} vanish in this
region, leaving the exchange factors at $n=0$. Regions near the
moving propagation fronts cannot supply a second finite term.
Indeed, for the pairs considered here $|c|+|n|=\Delta<1$.
In both terms the thermal factors supply decay
$\exp[-2\Delta(u+w+2v)]$ at large intervals, whereas the
cross-contact ratios can supply at most
$\exp[2(|c|+|n|)v]$, apart from the power-law factors at short
intervals and the fronts. These factors are integrable, including
the voltage sine at the local coincident-time singularities.
The regions moving to large times with $L$ are therefore
suppressed by the thermal decay.

It follows that
\begin{equation}
 \lim_{\zeta\to\infty}R_{c,n}(x,\zeta)=F_\Delta(c;x),
 \label{eq:C_resolved_limit}
\end{equation}
where we define
\begin{equation}
 F_\Delta(c;x)=\left.R_{c,0}(x,0)\right|_{\Delta\;\mathrm{fixed}}.
 \label{eq:C_resolved_response}
\end{equation}
The right-hand side is evaluated from
Eq.~\eqref{eq:C_full_kernel} with the original local exponent
$\Delta$ and with $n=0$ only in the cross-contact factors.
In particular, it does not set the local exponent equal to $c$.
From that integral, reversing $c$ and interchanging $\sigma=\pm1$
in the sum changes only the overall sign. Hence
$F_\Delta(-c;x)=-F_\Delta(c;x)$,
$F_\Delta(0;x)=0$, and $F_\Delta(\Delta;x)=R_\Delta^{\mathrm{ch}}(x)$.
The KFP limit~\eqref{eq:IV_resolved_KFP} follows immediately
from this oddness and from the two complementary mutual
neutral products. For these functions the same large-bias
argument also applies, with leading coefficient
$a_\Delta\sin(2\pi c)$.

\subsection{Leading correction for a selected quasiparticle}
\label{app:selected_short_flight}

Take $c=\delta_+>0$, $n=\delta_->0$ and
$\Delta=c+n<1$. To obtain the leading correction at fixed $x$, we
subtract the zero-delay response from
Eq.~\eqref{eq:C_full_kernel} before expanding at small $t_*$.
The dominant regions have two consecutive tunneling events at
different contacts separated by a time of order $t_*$.
Here ``consecutive'' refers to their chronological order: no other
event lies between their times. Their correlation on the common edge
has short-time power $\Delta$. Integration over this short interval
therefore supplies one power of $t_*$ from the measure and
$t_*^{-\Delta}$ from the correlator, giving
$\zeta^{1-\Delta}$ in the dimensionless response. Regions where
further events approach one another give higher powers in this
selected-species range. A Taylor expansion at fixed integration
times misses these contributions from intervals of order $t_*$.

We integrate over the short interval for each possible position of
the close pair among the four events, and add the resulting terms.
The other two intervals remain to be integrated. Denoting them by
$u,v$, their common thermal and voltage factor is
\begin{equation}
 J_\Delta(x)=\int_0^\infty\dd u\,\dd v\,
 \frac{\sin(xu/\pi)+\sin[x(u+v)/\pi]}
 {(S_uS_vS_{u+v})^\Delta}.
 \label{eq:C_short_integral}
\end{equation}
This integral converges for $0<\Delta<1$. When both remaining
intervals tend to zero together, the voltage sines vanish linearly
and make that region integrable as well.
The coefficient multiplying $J_\Delta$ comes from the integration
over the close pair. In that integral, the zero-delay correlator is
subtracted from the correlator with separated propagation fronts,
and the short interval is measured in units of $t_*$. This
subtraction gives a convergent dimensionless integral, which can be
evaluated using beta functions. Together with the exchange factors,
it gives the common coefficient
\begin{equation}
 \mathcal C_{\Delta,\theta}(x)=
 \frac{16\pi^{3\Delta-1}\Gamma(\Delta-1)\sin(\pi\Delta)}
 {\Gamma(\delta_+)\Gamma(\delta_-)}J_\Delta(x).
 \label{eq:C_short_coefficient}
\end{equation}
Here $\theta=\pi(\delta_+-\delta_-)$, so
$\delta_\pm=(\Delta\pm\theta/\pi)/2$. With
$\delta R_r=R_r(x,\zeta)-R_r(x,0)$, the leading corrections are
\begin{equation}
 \begin{aligned}
 \delta R_{\dd}
 &=\mathcal C_{\Delta,\theta}(x)\sin(\pi\delta_+)
 \zeta^{1-\Delta}+o(\zeta^{1-\Delta}),\\
 \delta R_{\uu}
 &=\mathcal C_{\Delta,\theta}(x)\sin(\pi\delta_-)
 \zeta^{1-\Delta}+o(\zeta^{1-\Delta}).
 \end{aligned}
 \label{eq:C_selected_correction}
\end{equation}
The integration over the close pair and over the two remaining
thermal intervals gives the same coefficient
$\mathcal C_{\Delta,\theta}$ in the two directions. Reversing the
preparation interchanges only the two displayed sine factors.
The common coefficient and the flight-time power therefore cancel
in the ratio. Whenever the leading coefficients are nonzero,
\begin{equation}
 \rho_f\equiv\lim_{\zeta\to0}
 \frac{\delta R_{\uu}}{\delta R_{\dd}}
 =\frac{\sin(\pi\delta_-)}{\sin(\pi\delta_+)},
 \label{eq:C_correction_ratio}
\end{equation}
and the half-angle identity gives
\begin{equation}
 \tan\frac\theta2=
 \tan\frac{\pi\Delta}{2}\frac{1-\rho_f}{1+\rho_f}.
 \label{eq:C_phase_from_corrections}
\end{equation}
These relations apply to the leading corrections. Their extraction
requires a short-flight range in which the higher terms can be
neglected; otherwise the full functions in
Eq.~\eqref{eq:C_full_kernel} are required. For a quasiparticle that
does not excite the upstream mode, $\delta_-=0$, both flight
corrections vanish and their ratio is undefined.

\subsection{High-bias form of the leading correction}
\label{app:J_high_bias}

The magnitude of the correction, unlike its directional ratio,
retains the voltage dependence of $J_\Delta(x)$. This function can
be evaluated by one real-time integral. Set $k=x/\pi$ and introduce
\begin{align}
 P_\Delta(t)&=S_t^{-\Delta}
       \int_0^t\dd u\,(S_uS_{t-u})^{-\Delta},
 \nonumber\\
 Q_\Delta(t)&=S_t^{-\Delta}
       \int_0^\infty\dd v\,(S_vS_{t+v})^{-\Delta},
 \nonumber\\
 J_\Delta(x)&=\int_0^\infty\dd t\,
             [P_\Delta(t)+Q_\Delta(t)]\sin(kt).
 \label{eq:C_J_one_dimensional}
\end{align}
The first sine in Eq.~\eqref{eq:C_short_integral} gives $Q_\Delta$;
setting $t=u+v$ in the second gives $P_\Delta$.
These are also the kernels of the equal-drain function in
Appendix B4 of Ref.~\cite{Sukhorukov2026}. Their explicit
hypergeometric forms, Eqs.~(B37) and (B38) of that reference, leave
only the integration over $t$. In its notation,
\begin{align}
 J_\Delta(x)&=\operatorname{Im}j_\Delta(k)
 \nonumber\\
 &=-\frac{\operatorname{Re}\!\left[
       e^{-\ii\pi\Delta/2}F_\Delta^{\dd}(E,0;T)\right]}
 {4\sin^2(\pi\Delta)\tau_0^{3\Delta}
             (\pi T/\hbar)^{3\Delta-2}},
 \qquad E=qV.
 \label{eq:C_J_previous_paper}
\end{align}
Here $j_\Delta$ is the dimensionless complex function defined in
Eq.~(B36) of that reference, whose argument is $E/(\pi T)$.
The function $F_\Delta^{\dd}$ is the same terminal function as in
Eq.~\eqref{eq:V_unresolved_coefficients}. Thus its known high-bias
expansion also determines the flight-time coefficient. The
subtractions in the definition of $j_\Delta$ are real and do not
alter the imaginary part used here.

Two time ranges contribute when $x\gg1$. The kernel $P_\Delta(t)$
has the short-time form
$B(1-\Delta,1-\Delta)t^{1-3\Delta}$, where $B$ is the beta
function. In $Q_\Delta(t)$, the remaining interval $v$ need not be
short. For $\Delta<1/2$, its integral at $t=0$ is finite and gives
$\int_0^\infty\dd v\,S_v^{-2\Delta}
=2^{2\Delta-1}B(\Delta,1-2\Delta)$.
Consequently $Q_\Delta(t)\propto t^{-\Delta}$ in this range: one
interval remains of thermal size. For $\Delta>1/2$, the region
$v\sim t$ instead gives
$Q_\Delta(t)\sim B(1-\Delta,2\Delta-1)t^{1-3\Delta}$.
Both intervals are then short. At $\Delta=1/2$, the integral
between these ranges is logarithmic.

For fixed $\Delta\ne1/2$, retaining the first contribution from
each time range gives
\begin{equation}
 J_\Delta(x)\simeq
 C_{\mathrm s}(\Delta)k^{3\Delta-2}
 +C_{\mathrm t}(\Delta)k^{\Delta-1},
 \qquad k=\frac{x}{\pi},
 \label{eq:C_J_high_bias}
\end{equation}
with
\begin{align}
 C_{\mathrm s}(\Delta)
 &=\frac{\pi^2\Gamma(2\Delta-1)\sin(\pi\Delta/2)}
 {\Gamma(\Delta)^2\Gamma(3\Delta-1)\sin^2(\pi\Delta)},
 \nonumber\\
 C_{\mathrm t}(\Delta)
 &=2^{2\Delta-1}\Gamma(\Delta)\Gamma(1-2\Delta)
                         \cos(\pi\Delta/2).
 \label{eq:C_J_coefficients}
\end{align}
The subscripts label the range with two short intervals and the
range with one thermal interval. These coefficients also follow
directly by inserting Eqs.~(B40) and (B41) of
Ref.~\cite{Sukhorukov2026} into
Eq.~\eqref{eq:C_J_previous_paper}. They are understood by
continuation where an individual beta-integral representation
requires subtraction; in particular, $C_{\mathrm s}(1/3)=0$.
The thermal term dominates below $\Delta=1/2$ and the short-time
term above it. Their relative power is $|2\Delta-1|$, so the two
contributions can remain comparable well above $x=1$, especially
near $\Delta=1/2$.

At the threshold the poles of the two coefficients cancel.
Keeping the resulting constant as well as the logarithm gives
\begin{equation}
 J_{1/2}(x)\simeq\sqrt{\frac{\pi}{2k}}
 \left[\ln(32k)+\gamma_E+\frac{\pi}{2}\right],
 \label{eq:C_J_half}
\end{equation}
where $\gamma_E$ is Euler's constant. The leading powers are
therefore $x^{\Delta-1}$ for $\Delta<1/2$,
$x^{-1/2}\ln x$ at $\Delta=1/2$, and $x^{3\Delta-2}$ for
$\Delta>1/2$. Negative bias follows from oddness.
These are asymptotes of the coefficient of the leading
flight-time correction. Applying them to
Eq.~\eqref{eq:C_selected_correction} requires the overlapping
range $1\ll|x|\ll1/\zeta$ as well as the tunneling conditions
of Sec.~\ref{sec:validity}; their accuracy alone does not bound
the omitted powers of $\zeta$.

\subsection{The KFP component pairs}
\label{app:KFP_short_flight}

For the same-component pair, $c=1/6$, $n=1/2$ and
$\theta=-\pi/3$. Defining
$H(x)=\mathcal C_{2/3,-\pi/3}(x)/2$, Eq.~\eqref{eq:C_selected_correction}
becomes
\begin{equation}
 \begin{aligned}
 \delta R_{\dd}^{\mathrm s}
 &=H(x)\zeta^{1/3}+o(\zeta^{1/3}),\\
 \delta R_{\uu}^{\mathrm s}
 &=2H(x)\zeta^{1/3}+o(\zeta^{1/3}).
 \end{aligned}
 \label{eq:C_KFP_same_correction}
\end{equation}
For this pair the high-bias coefficient approaches a constant,
but its leading thermal correction decays only as $x^{-1/3}$:
\begin{align}
 J_{2/3}(x)\simeq{}&\pi B(1/3,1/3)
 \nonumber\\
 &-\frac32\,2^{1/3}\Gamma(2/3)^2(x/\pi)^{-1/3}.
 \label{eq:C_J_KFP_limit}
\end{align}
The first term is $J_{2/3}(\infty)
=\sqrt{3}\,\Gamma(1/3)^3/2$. There is no logarithm at
$\Delta=2/3$. Thus the leading same-component flight correction
to the mean current becomes independent of bias in the common
high-bias, short-flight range, while its approach to that limit
can remain visible.

The opposite-component pair has $c+n=-1/3$ while
$\Delta=2/3$. The contributions from a close pair can now contain
terms of order $\zeta^{2/3}$. Integrating over the remaining times
also produces terms proportional to
$u^{-1}S_v^{-4/3}\sin(xv/\pi)$ as $u\to0$. An integral over
$1/u$ would produce a logarithm, but these terms enter the remote
current with opposite signs and cancel. One must also include the
region where a third event occurs within the same short interval,
for which the close-pair approximation alone is insufficient.
The coefficient of a possible logarithm from that region is
proportional to
\begin{equation*}
 \sin(\pi n)
 \bigl\{\sin[\pi(\Delta+c)]-\sin[\pi(\Delta+n)]\bigr\}.
\end{equation*}
This vanishes for both $(c,n)=(1/6,-1/2)$ and its reflection.
There is consequently no $\zeta^{2/3}\log(1/\zeta)$ term in this
remote response. Terms proportional to $\zeta^{2/3}$ without the
logarithm remain. Their coefficient in each direction requires the
finite contributions from both the close-pair and three-event
regions. We do not derive these coefficients separately, since the
fits use the full integral in Eq.~\eqref{eq:C_full_kernel}, which
already includes them. The selected-species coefficient in
Eq.~\eqref{eq:C_selected_correction} assumes $c,n>0$ and cannot be
used for this opposite-component pair.

For a fixed mixture, Eq.~\eqref{eq:III_mixture} multiplies the
leading same-component correction by $(1+\kappa)/2$. Its directional
ratio is therefore still two when that leading contribution is
nonzero, and does not determine $\kappa$. The full component
functions in Eq.~\eqref{eq:C_full_kernel} retain the additional
voltage and propagation dependence needed for a mixture fit.

% RI-006 Sections II--V reading candidate v2, 15 December 2026.
% Appendix D: explanatory rewrite in the reduced-current notation of Ref. [1].
% Existing Sections II--IV and Appendices A--C are not modified.
\section{Propagation in the cubic interference current}
\label{app:AB_flight}

We calculate the finite-flight correction to the reduced complex terminal
coefficient $\mathcal I_b$ used in Ref.~\cite{Sukhorukov2026} and in
Eq.~\eqref{eq:V_AB_harmonic}. The common prefactor
$2q|\Gamma_A\Gamma_B\Gamma_C|/\hbar^3$ and the AB phase remain outside
this coefficient; $\mathcal I_b$ has units of time squared.
The calculation below retains the propagation times in the
complete cubic current and then extracts the leading change from its
unresolved value $\mathcal I_b^{(0)}$.

We consider the same quasiparticle at all three contacts, with
downstream and upstream correlation weights $\delta_+$ and $\delta_-$,
$\Delta=\delta_++\delta_-$, and $\theta=\pi(\delta_+-\delta_-)$.
The oriented loop is $0\to1\to2\to0$, with amplitude product
$\Gamma_A\Gamma_B\Gamma_C=\Gamma_{10}\Gamma_{21}\Gamma_{02}$.
All segment indices below are understood modulo three. For the doublet
application in Sec.~\ref{sec:AB_robust_predictions}, this calculation is
used for each component in the common-basis, component-preserving
interferometer model specified there.

\subsection{The terminal coefficient at finite flight time}
\label{app:AB_full_kernel}

The contacts bordering segment $C_a$ are separated by $D_a>0$ in the
downstream coordinate. The magnitudes of the charged and neutral flight
times are $t_{c,a}=D_a/v_c$ and $t_{n,a}=D_a/|v_n|$.
Their sum is the relative delay $t_{*,a}=t_{c,a}+t_{n,a}$ measured by the
two-contact response. The neutral mode propagates in the opposite
direction, so the signed times entering its correlator are
$\tau_{a,c}=t_{c,a}$ and $\tau_{a,n}=-t_{n,a}$.
For mode labels $j=c,n$, write
$g_c(t)=g_{\delta_+}^{>}(t)$ and $g_n(t)=g_{\delta_-}^{>}(t)$, using
the thermal function and common time regulator in
Eq.~\eqref{eq:II_thermal_correlator}.

At cubic order, one tunneling event comes from the current operator and
two from the tunneling Hamiltonian. Set the current-operator time to zero
and write the earlier times as $0>t_1>t_2$, with positive intervals
$u=-t_1$ and $v=t_1-t_2$. For the current operator at contact
$C_{a-1}\to C_a$, the event at $t_1$ can share either $C_{a-1}$ or
$C_a$ with it. These two contact orderings probe downstream or upstream
propagation, respectively, and are denoted by $\dd$ and $\uu$.
Before taking the commutators, the corresponding ordered correlators are
\begin{align}
 P_a^{\dd}(u,v)={}&\prod_{j=c,n}
 g_j(u-\tau_{a-1,j})g_j(v-\tau_{a+1,j})
 \nonumber\\[-1pt]
 &\hspace{18mm}\times g_j(u+v+\tau_{a,j}),
 \nonumber\\
 P_a^{\uu}(u,v)={}&e^{\ii\theta}\prod_{j=c,n}
 g_j(u+\tau_{a,j})g_j(v+\tau_{a+1,j})
 \nonumber\\[-1pt]
 &\hspace{18mm}\times g_j(u+v-\tau_{a-1,j}).
 \label{eq:D_AB_products}
\end{align}
The factor $e^{\ii\theta}$ comes from the fixed ordering of operators
on distinct edges, as in Ref.~\cite{Sukhorukov2026}. It is retained
together with the phases of the spatially shifted correlators.

The commutator between two contacts changes when a mode has had time to
propagate from one to the other. For a positive time interval $t$, its
exchange factors are
\begin{equation}
 \chi_a^{\dd}(t)=e^{2\pi\ii\delta_+\Theta_H(t-t_{c,a})},
 \qquad
 \chi_a^{\uu}(t)=e^{2\pi\ii\delta_-\Theta_H(t-t_{n,a})},
 \label{eq:D_AB_exchange}
\end{equation}
where $\Theta_H$ is the Heaviside function. Expanding each double
commutator into its four ordered products gives
\begin{align}
 M_a^{\dd}={}&[1-\chi_{a-1}^{\dd}(u)]
 [1-\chi_a^{\uu}(u+v)\chi_{a+1}^{\dd}(v)]P_a^{\dd},
 \nonumber\\
 M_a^{\uu}={}&[1-\chi_a^{\uu}(u)]
 [1-\chi_{a-1}^{\dd}(u+v)\chi_{a+1}^{\uu}(v)]P_a^{\uu}.
 \label{eq:D_AB_nested}
\end{align}
Both the correlation functions and the exchange factors therefore retain
the flight times. Shifting only the correlation functions would omit
part of the current response.

The voltage factors involve the cyclic released energies
$\epsilon_a=q(V_a-V_{a+1})$. The contributions associated with a current
event at contact $C_{a-1}\to C_a$ are
\begin{align}
 J_a^{\dd}={}&-\ii\int_0^\infty\!\dd u\,\dd v\,
 e^{-\ii\epsilon_{a-1}u/\hbar+\ii\epsilon_av/\hbar}M_a^{\dd}(u,v),
 \nonumber\\
 J_a^{\uu}={}&-\ii\int_0^\infty\!\dd u\,\dd v\,
 e^{-\ii\epsilon_{a-1}u/\hbar+\ii\epsilon_{a+1}v/\hbar}M_a^{\uu}(u,v).
 \label{eq:D_AB_QPC_integrals}
\end{align}
Put $J_a=J_a^{\dd}+J_a^{\uu}$. Each collecting terminal receives
current from its two adjacent contacts, with opposite incidence signs.
The reduced coefficient of its AB harmonic is consequently
\begin{equation}
 \mathcal I_b=J_{b+1}-J_b.
 \label{eq:D_AB_terminal}
\end{equation}
This is the terminal combination of Ref.~\cite{Sukhorukov2026}, without
an additional normalization. The same positive time regulator must be
kept in all products until this difference is formed. In particular,
$\sum_b\mathcal I_b=0$ follows directly from
Eq.~\eqref{eq:D_AB_terminal}. Equations~\eqref{eq:D_AB_products}--\eqref{eq:D_AB_terminal}
retain arbitrary flight times within the local edge model and the
cubic tunneling expansion. Their unresolved limit gives
$\mathcal I_b^{(0)}$.

\subsection{The leading correction and its local voltage dependence}
\label{app:AB_short_flight}

Take $\delta_+,\delta_->0$ and $0<\Delta<1$. Every relative flight
time must be short compared with the thermal time $\hbar/T$ and the
times set by the nonzero voltage drops. For the central-source
preparation of Table~\ref{tab:bias_preparations}, these conditions are
$\zeta_a=Tt_{*,a}/\hbar\ll1$ and $|x|\zeta_a\ll1$, with $x=qV/T$.

The leading correction comes from intervals in which two successive
tunneling events are separated by a time of order $t_{*,a}$.
For example, events at contacts $B$ and $C$ share segment $C_2$ and
combine the transfers $C_1\to C_2\to C_0$. Integrating their small
time separation leaves an effective transfer between $C_1$ and $C_0$;
its remaining correlation has the same voltage dependence as tunneling
through a single QPC. This is a contribution to the existing cubic
current, not an additional contact in the device.

On the shared segment, the correlation has power $\Delta$.
Resolving its charge and neutral propagation fronts changes the time
integral by a term proportional to $t_{*,a}^{1-\Delta}$.
A Taylor expansion of the shifted correlators before integration misses
this fractional power. For one of the downstream time intervals, the
required difference is
\begin{align}
 &\int_0^\infty\!\dd s\,
 \left[
 \frac{\Theta_H(s-t_{c,a})}
 {(s-t_{c,a})^{\delta_+}(s+t_{n,a})^{\delta_-}}
 -s^{-\Delta}
 \right]
 \nonumber\\
 &\hspace{15mm}=t_{*,a}^{1-\Delta}\,
 \mathrm B(1-\delta_+,\Delta-1).
 \label{eq:D_AB_subtracted_pair}
\end{align}
Here $\mathrm B(a,b)=\Gamma(a)\Gamma(b)/\Gamma(a+b)$ is the beta
function. The displayed difference is
convergent, although its two terms cannot be integrated separately.
The upstream interval gives the same expression with $\delta_+$ and
$\delta_-$ interchanged.

There are also intervals between the two propagation fronts in which
the exchange factors in Eq.~\eqref{eq:D_AB_nested} differ from their
unresolved values. Their integrals give complementary parts of the
same beta integral. Adding these contributions and both contact time
orderings removes the dependence on how $t_{*,a}$ is divided between
$t_{c,a}$ and $t_{n,a}$ at leading order.

The terminal subtraction $J_{b+1}-J_b$ cancels the terms independent of
bias before the remaining time is integrated. The surviving voltage
factors form sines. With that remaining time measured in units
$\hbar/(\pi T)$, the complete leading difference is
\begin{align}
 \delta\mathcal I_b\simeq{}&
 \frac{8\pi^2e^{\ii\theta/2}\tau_0^{3\Delta}}
 {\Gamma(\delta_+)\Gamma(\delta_-)\Gamma(2-\Delta)}
 \left(\frac{\pi T}{\hbar}\right)^{2\Delta-1}
 \nonumber\\
 &\times\int_0^\infty\!\frac{\dd t}{(\sinh t)^{2\Delta}}
 \biggl[
 t_{*,b+1}^{1-\Delta}
 \sin\!\left(\frac{\epsilon_{b-1}t}{\pi T}\right)
 \nonumber\\[-1pt]
 &\hspace{24mm}-t_{*,b-1}^{1-\Delta}
 \sin\!\left(\frac{\epsilon_bt}{\pi T}\right)
 \biggr],
 \label{eq:D_AB_terminal_sines}
\end{align}
where $\delta\mathcal I_b=\mathcal I_b-\mathcal I_b^{(0)}$.
The thermal power $2\Delta$ comes from the two edges remaining after
the close events have been combined. It is the same power as for a local
QPC current. Its sine transform is
\begin{equation}
 \int_0^\infty\!\dd t\,
 \frac{\sin(yt/\pi)}{(\sinh t)^{2\Delta}}
 =\frac{f_\Delta(y)}
 {4\sin(\pi\Delta)\pi^{2\Delta-1}},
 \label{eq:D_AB_local_transform}
\end{equation}
where $f_\Delta$ is defined in Eq.~\eqref{eq:A_local_function}.
The sine ensures convergence at the origin for $\Delta<1$.

Using Eq.~\eqref{eq:D_AB_local_transform} in
Eq.~\eqref{eq:D_AB_terminal_sines} gives the real coefficient
\begin{equation}
 B_{\Delta,\theta}
 =-\frac{2\pi\Gamma(\Delta-1)}
 {\Gamma(\delta_+)\Gamma(\delta_-)}>0
 \label{eq:D_AB_fusion_coefficient}
\end{equation}
and the leading terminal corrections
\begin{align}
 \delta\mathcal I_b={}&
 \tau_0^{3\Delta}\left(\frac{T}{\hbar}\right)^{3\Delta-2}
 \biggl\{B_{\Delta,\theta}e^{\ii\theta/2}
 \biggl[
 \zeta_{b+1}^{1-\Delta}
 f_\Delta\!\left(\frac{\epsilon_{b-1}}{T}\right)
 \nonumber\\[-1pt]
 &\hspace{16mm}-\zeta_{b-1}^{1-\Delta}
 f_\Delta\!\left(\frac{\epsilon_b}{T}\right)
 \biggr]
 +o\!\left(\max_a\zeta_a^{1-\Delta}\right)
 \biggr\}.
 \label{eq:D_AB_general_leading}
\end{align}
The asymptote keeps the device's length and velocity ratios fixed:
the reduced times $\zeta_a$ tend to zero together at fixed
$\epsilon_a/T$. The prefactor has units of time squared, as required
for $\mathcal I_b$.

For $V_1=V$ and $V_0=V_2=0$, the released energies are
$\boldsymbol\epsilon=(-qV,qV,0)$, and
Eq.~\eqref{eq:D_AB_general_leading} reduces to
Eq.~\eqref{eq:V_AB_leading}. The events sharing $C_2$ correct the
harmonic in drain $0$, while those sharing $C_0$ correct drain $2$.
The two events on the source segment $C_1$ instead leave a transfer
between equal-potential drains. Its local current vanishes because
$f_\Delta(0)=0$, which removes $t_{*,1}$ from the leading correction.
The source delay remains in the full kernels and can enter higher
powers of the flight times at the same cubic tunneling order.

For either KFP charge-$e/3$ component, $\delta_+=1/6$,
$\delta_-=1/2$, and $\Delta=2/3$. Thus
$\theta=-\pi/3$, $B_{2/3,-\pi/3}=2.58710956\ldots$, and the leading
power is $\zeta_a^{1/3}$. With the common mode basis and
species-preserving transfers used here, the two components have the
same $\mathcal I_b$; their contact products multiply this common
function and are added as complex current coefficients.

\subsection{The chiral dark harmonic at finite separation}
\label{app:AB_dark}

Suppose the tunneling quasiparticle excites only the downstream mode,
so $\delta_-=0$. The edge may still support an upstream neutral mode;
it does not participate in this quasiparticle operator.
Equation~\eqref{eq:D_AB_nested} then gives $M_a^{\uu}=0$ before
integration. In the fractional range $0<\Delta<1$, the remaining
kernel has support only for $u>t_{c,a-1}$ and $v>t_{c,a+1}$.
Shift these intervals to $s=u-t_{c,a-1}>0$ and
$t=v-t_{c,a+1}>0$, and put
$t_{\rm loop}=t_{c,0}+t_{c,1}+t_{c,2}$.
The product of correlators becomes
$g_\Delta^>(s)g_\Delta^>(t)g_\Delta^>(s+t+t_{\rm loop})$,
which is symmetric under $s\leftrightarrow t$.

For the source on $C_1$ and equal-potential drains, the two contact
contributions to drain $2$ acquire the same propagation phase
$e^{-\ii qVt_{c,1}/\hbar}$. With $E=qV$, their difference is
\begin{align}
 \mathcal I_2=J_0-J_2={}&-\ii(1-e^{2\pi\ii\Delta})^2
 e^{-\ii Et_{c,1}/\hbar}
 \nonumber\\
 &\times\int_0^\infty\!\dd s\,\dd t\,
 g_\Delta^>(s)g_\Delta^>(t)g_\Delta^>(s+t+t_{\rm loop})
 \nonumber\\
 &\times\left(e^{-\ii Et/\hbar}-e^{-\ii Es/\hbar}\right)=0.
 \label{eq:D_AB_dark_integral}
\end{align}
The voltage bracket is antisymmetric, so the cancellation holds for
arbitrary ballistic flight times, including unequal segment lengths.
It concerns the cubic AB harmonic in drain $2$, not its nonoscillating
current. The bright harmonic in drain $0$ can still depend on
$t_{\rm loop}$. Its finite-flight behavior must be obtained from the
full chiral kernel; setting $\delta_-=0$ in the fractional-power term
derived for $\delta_+,\delta_->0$ does not determine it.

\end{document}